\documentclass[conference,compsoc]{IEEEtran}
\IEEEoverridecommandlockouts

\usepackage{cite}
\usepackage{amsmath,amssymb,amsfonts}
\usepackage{graphicx}
\usepackage{gensymb}
\usepackage{caption}
\usepackage{amsmath}

\usepackage{algorithm}
\usepackage{algpseudocode}
\graphicspath{ {./Images/} }
\usepackage{booktabs}
\usepackage{amsthm}

\usepackage{amsmath}
\usepackage{amssymb}

\usepackage{tikz}
\usepackage{pgfplots}

\usetikzlibrary{
    arrows.meta,
    positioning,
    shapes.geometric,
    shapes.multipart,
    fit,
    calc
}

\pgfplotsset{compat=1.18}

\theoremstyle{definition}
\newtheorem{definition}{Definition}

\theoremstyle{plain}
\newtheorem{theorem}{Theorem}

\newtheorem{corollary}{Corollary}

\theoremstyle{remark}

\usepackage{textcomp}
\usepackage{xcolor}
\def\BibTeX{{\rm B\kern-.05em{\sc i\kern-.025em b}\kern-.08em
    T\kern-.1667em\lower.7ex\hbox{E}\kern-.125emX}}
\begin{document}

\title{{Differential Privacy for Antennas (DPA): A Physical Layer Privacy Metric for Secure Communication
}
\thanks{}
}

\author{\IEEEauthorblockN{Omar Ansari}
\IEEEauthorblockA{\textit{School of Computing} \\
\textit{University of Nebraska-Lincoln}\\
Lincoln, NE, USA \\
hansari2@huskers.unl.edu}
\and
\IEEEauthorblockN{Naveed Aman}
\IEEEauthorblockA{\textit{School of Computing} \\
\textit{University of Nebraska-Lincoln}\\
Lincoln, NE, USA  \\
naveed.aman@unl.edu}
}

\maketitle

\begin{abstract}

Physical layer security (PLS) exploits the characteristics of wireless propagation and antennas to provide security at waveform level. This work focuses on transmitted symbol privacy in PLS systems, examining an eavesdropper’s ability to distinguish between transmitted symbols. Existing PLS techniques are commonly evaluated using metrics such as bit error rate (BER), secrecy capacity, mutual information leakage, and physical layer randomness (PLR). Although these metrics characterize communication reliability, secrecy, information leakage, and statistical randomness, respectively, they do not quantify the distinguishability of transmitted symbols at an eavesdropper. Differential privacy (DP) provides measurable privacy guarantees by limiting how much an observer can infer about an input from its output. It has been successfully applied to statistical data release and machine learning. This ability to limit inference makes DP a natural framework for quantifying an eavesdropper’s ability to distinguish transmitted symbols. This paper introduces DP as a novel privacy metric for directional modulation (DM) based PLS systems. By modeling the eavesdropper channel as a binary symmetric channel (BSC), a closed-form relationship between the privacy budget and eavesdropper BER is derived and its analytical properties are studied. It is shown that perfect differential privacy is achieved if and only if BER is equal to $0.5$. This result challenges the widespread practice of interpreting a high eavesdropper BER as an indicator of strong security without considering its proximity to the ideal value of $0.5$. To bridge theoretical privacy with practical cryptographic security, physical layer randomness is further employed to derive differential privacy bounds. Simulation results based on NIST statistical randomness testing (STS) demonstrate that only BER values within the interval $[0.49,0.51]$ satisfy all randomness requirements, yielding an equivalent differential privacy budget of $|\epsilon| \leq 0.04$. This corresponds to an eavesdropper advantage of $1\%$ over random guessing or normalized worst-case distinguishability of $2\%$ between the transmitted symbols from Eve's perspective. Finally, simulation and experimental results suggest that several high BER DM techniques reported in the literature correspond to weaker differential privacy despite acceptable communication security performance. The proposed framework, therefore, establishes differential privacy as a rigorous and practically meaningful metric for evaluating PLS.

\end{abstract}


%%%%%%%%%%%%%%%%%%%%%%%%%%%%%%%%%%%%%%%
\section{Introduction}
The broadcast nature of wireless communication makes transmitted information inherently vulnerable to passive eavesdropping. As wireless networks evolve toward highly connected 5G and 6G systems, physical layer security (PLS) has received increasing attention as a complementary approach for protecting wireless transmissions by exploiting propagation characteristics, channel randomness, interference, and the spatial degrees of freedom offered by multi-antenna systems \cite{Ansari2022DMSurvey, Kaur2024RISPLSSurvey, Pradhan2024URLLCPLS, Chen2025DMSurvey}. Recent developments in reconfigurable intelligent surfaces, near-field communication \cite{Xu2025NearFieldPLS}, movable antennas \cite{Cheng2025MovablePLS}, and fluid antenna systems \cite{Li2025FluidSecure, Liu2025FluidIndex} further illustrate the growing role of physical layer mechanisms in securing future wireless networks \cite{Lou2026MovableNOMA, Shang2026CoopMA}.

Directional modulation (DM) is an important class of antenna based PLS techniques in which the information signal is intentionally made dependent on spatial direction. Unlike conventional beamforming, which primarily controls the spatial distribution of transmitted power, DM manipulates the amplitude and/or phase of the transmitted waveform such that the desired constellation is preserved toward the intended receiver while distorted constellations are observed elsewhere \cite{Ansari2022DMSurvey}. This spatially selective distortion limits the ability of an unintended receiver to correctly recover the transmitted information. Recent DM and related antenna based secure transmission techniques have continued to exploit spatial modulation, dynamic antenna configurations \cite{Cheng2025MovablePLS}, frequency-diverse arrays \cite{Zhao2025MFDA}, and antenna subset selection \cite{Ansari2025SLLHD} to enhance confidentiality against passive eavesdroppers. In Antenna subset modulation (ASM), for example, the active antenna configuration is varied across transmitted symbols, generating direction-dependent amplitude and phase distortions while maintaining coherent reception along the intended direction \cite{Ansari2025SLLHD}.

The security of DM and related PLS techniques is commonly evaluated using communications and information-theoretic measures such as bit error rate (BER), secrecy capacity, and mutual information \cite{Silva2024DDM}. Among these, BER remains particularly attractive because it is intuitive, computationally inexpensive, and directly measurable in both simulations and experiments. Consequently, a high BER at the eavesdropper is frequently interpreted as evidence of strong PLS. However, BER fundamentally measures decoding reliability rather than providing information about privacy of the transmitted symbols. More importantly, the qualitative objective of achieving a ``high BER'' does not specify how close the eavesdropper must be to random guessing. For binary signaling, BER values of $0.30$, $0.40$, $0.45$, and $0.49$ all indicate degraded communication, yet they correspond to substantially different inference capabilities. Recent studies have therefore begun to examine information leakage and other privacy-oriented measures in addition to conventional BER and secrecy-rate based evaluation \cite{Silva2024DDM}.

Another perspective is provided by physical layer randomness (PLR), which evaluates the statistical randomness of information recovered by an eavesdropper using NIST's statistical test suite (STS). PLR has been used to examine whether the distorted data observed outside the intended direction exhibits cryptographic randomness, thereby providing a security interpretation beyond communication reliability alone \cite{Ansari2025SLLHD}. Such analysis is useful because a high BER does not necessarily imply that the recovered bit sequence behaves as a random sequence. However, PLR requires extensive statistical testing and does not directly provide a compact parameter quantifying how distinguishable transmitted symbols are from the eavesdropper's perspective.

This paper focuses on a specific question, which we refer to as \emph{transmitted symbol privacy}. Differential privacy (DP) is well suited for this interpretation because it bounds how much the probability of an observation can change when the underlying input changes. Although DP was developed originally for privacy-preserving data analysis, recent work has started to use the same idea in wireless systems. In federated learning, for example, receiver noise and fading have been treated as useful sources of randomness for providing privacy guarantees \cite{Hu2025DPISACFL,Liang2026DPFree,Liang2026DPPerk}. More recently, modulation rotation and inter-symbol interference have also been studied as physical layer mechanisms that can provide differential privacy directly through the communication process \cite{Varasteh2026DP}. The connection of differential privacy to DM is natural. From Eve's point of view, the transmitted symbol is the input to a physical layer transformation whose output depends on direction, channel conditions, and the modulation process. If two different transmitted symbols produce very similar observation distributions at Eve, then the symbols are difficult to distinguish. Differential privacy provides a formal way to quantify exactly this behavior. We therefore propose DP as a privacy metric for DM-based PLS. Under an effective binary symmetric channel (BSC) model for Eve, the DP privacy budget can be written directly in terms of the eavesdropper BER. This does not replace BER. Instead, it gives BER a privacy interpretation and makes it possible to quantify how far Eve is from the random-guessing point.

The main contributions of this work are as follows:

\begin{itemize}

\item We introduce differential privacy as a novel metric for transmitted symbol privacy in directional modulation based PLS systems. Alternative transmitted symbols are treated as neighboring inputs, and Eve's observation is treated as the output of the physical layer mechanism.

\item For an effective BSC model of Eve's reception, we derive a closed form relationship between BER and the differential privacy budget. The analysis shows that perfect differential privacy, $\epsilon=0$, occurs if and only if Eve's effective BER is $0.5$. Since an eavesdropper can invert its detected bits whenever the measured BER exceeds $0.5$, such values do not provide additional privacy beyond the random guessing point.

%\item We study the behavior of the proposed metric as BER moves away from $0.5$ and relate the privacy budget to Eve's symbol-guessing probability and to conventional information-theoretic security measures.

\item We use Physical Layer Randomness together with the NIST Statistical Test Suite \cite{NISTSTS} to establish a practical BER region for strong randomness. The interval $[0.49,0.51]$ corresponds to approximately $|\epsilon|\leq0.04$, limiting Eve's probability of correctly identifying a binary symbol to about $51\%$. This represents only a $1\%$ absolute advantage over random guessing, or equivalently, a $2\%$ normalized worst-case distinguishability between the transmitted symbols.

\item We evaluate the proposed metric using simulations on different optimization algorithms of Antenna Subset Modualtion. Moreover, we experimentally validate the idea using software defined radios (SDRs). The results show how privacy varies with Eve's direction and demonstrate that BER values commonly described as high can still correspond to noticeably different privacy guarantees.

\end{itemize}

The remainder of the paper is organized as follows. Section~II reviews commonly used PLS metrics and their limitations. Section~III develops the differential privacy formulation and its relationship with BER. Section~IV presents the system model and the antenna subset configurations used in the evaluation. Section~V presents the simulation and experimental results, and Section~VI concludes the paper.

\section{Existing Physical Layer Security Metrics and Their Limitations}

PLS has been evaluated from communications, information-theoretic, and cryptographic perspectives \cite{Mukherjee2014PLS}. Accordingly, different metrics capture different aspects of security. BER and EVM quantify communication degradation, secrecy capacity measures achievable confidential rate, mutual information characterizes average information leakage, and PLR evaluates statistical randomness. 
These metrics and their limitations are discussed in this section, motivating the need for a privacy metric.

%Table~\ref{tab:metrics_comparison} summarizes these metrics and their limitations. 

\begin{table*}[t]
\centering
\caption{Comparison of Existing Physical Layer Security Metrics with Differential Privacy}
\label{tab:metrics_comparison}
\renewcommand{\arraystretch}{1.15}
\begin{tabular}{p{2.5cm} p{4.0cm} p{4.5cm} p{4.5cm}}
\hline
\textbf{Metric} & \textbf{Measures} & \textbf{Advantages} & \textbf{Limitations} \\
\hline

BER &
Communication reliability at Eve &
Simple and directly measurable &
Does not directly quantify transmitted-symbol privacy \\

Secrecy Capacity &
Maximum secure transmission rate &
Strong information-theoretic foundation bassed on Shannon's channel capacity &
Requires channel information \\

Mutual Information &
Average information leakage &
Strong theoretical interpretation &
Does not directly provide a worst-case distinguishability \\

Min-Entropy &
Maximum attacker success probability &
Quantifies wosrt-case information leakage &
Requires the underlying probability distribution \\

EVM &
Constellation distortion &
Easy to compute from received IQ samples &
Measures distortion rather than privacy \\

Physical Layer Randomness &
Cryptographic randomness based on NIST Statistical Test Suite &
Directly evaluates encryption strength at PHY layer &
Computationally intensive \\

\textbf{Differential Privacy (Proposed)} &
Eve's ability to distinguish between transmitted symbols &
Provides a formal bound on symbol distinguishability, directly related to BER &
BER-to-DP mapping depends on the adopted channel model
\\

\hline
\end{tabular}
\end{table*}

\subsection{Bit Error Rate}

BER is the most widely used practical metric for evaluating DM security. Early DM, switched array, and antenna subset schemes commonly demonstrated security through low error rates toward Bob and high error rates elsewhere \cite{Daly2009DM, Hong2011DM, Ding2013DM, Valliappan2013ASM, Alotaibi2016SPA}. For transmitted bit $X$ and Eve's detected bit $\hat{X}$,

\begin{equation}
P_e=\Pr(\hat{X}\neq X).
\label{eq:ber_metric}
\end{equation}

BER is simple, experimentally measurable, and does not require full knowledge of Eve's channel. However, it measures decoding reliability rather than privacy. In particular, describing Eve's BER as ``high'' does not specify how close she is to random guessing. A BER of $0.30$, $0.40$, or $0.49$ represents very different inference capabilities.

For binary signaling, $P_e=0.5$ is the random guessing point. Values above $0.5$ do not provide additional privacy because Eve can invert her decisions and obtain an equivalent BER below $0.5$. Thus, privacy depends on the distance from $0.5$, rather than on BER magnitude alone. Practical massive-MIMO measurements also show that directional transmission does not necessarily prevent useful eavesdropping observations \cite{Yeh2021MIMO}.

\subsection{Secrecy Capacity}

The wiretap channel provides an information-theoretic basis for secure communication \cite{Wyner1975Wiretap, Csiszar1978Confidential}. A commonly used secrecy capacity formula is

\begin{equation}
C_s=\left[C_B-C_E\right]^+,
\label{eq:secrecy_capacity}
\end{equation}
where $C_B$ and $C_E$ are the capacities of Bob's and Eve's channels, respectively. Secrecy capacity quantifies the maximum secure transmission rate and has motivated many PLS techniques, including artificial noise and multi-antenna transmission \cite{Goel2008AN,Mukherjee2014PLS}. Its limitation for the present problem is that it is a rate measure and generally requires information about Eve's channel. It does not directly quantify the distinguishability of individual transmitted symbols.

\subsection{Mutual Information}

Mutual information measures the statistical dependence between the transmitted variable $X$ and Eve's observation $Y_E$:

\begin{equation}
I(X;Y_E)
=
\sum_{x,y}
p(x,y)
\log_2
\frac{p(x,y)}{p(x)p(y)}.
\label{eq:mutual_information}
\end{equation}
When $X$ and $Y_E$ are independent, $I(X;Y_E)=0$. Mutual information therefore provides a meaningful measure of average information leakage and has also been used to study leakage in dynamic DM systems \cite{Silva2024DDM}. Its key distinction from DP is that mutual information is an average quantity over the joint distribution. It does not directly bound the worst-case change in Eve's observation when one transmitted symbol is replaced by another. A related measure is min-entropy,

\begin{equation}
H_{\infty}(X)
=
-\log_2\left(\max_x p_X(x)\right),
\end{equation}
which is related to an adversary's best guessing probability. However, it requires knowledge of the underlying probability distribution function $p_X(x)$ and is less commonly used in practical DM evaluation.

\subsection{Error Vector Magnitude}

EVM measures the displacement of received constellation points from their ideal locations. A normalized RMS EVM can be expressed as

\begin{equation}
\mathrm{EVM}
=
\sqrt{
\frac{\sum_{k=1}^{N_s}|\hat{s}_k-s_k|^2}
{\sum_{k=1}^{N_s}|s_k|^2}
}.
\label{eq:evm}
\end{equation}

Here, $N_s$ denotes the number of evaluated symbols, $s_k$ is the $k^{th}$ ideal reference symbol, and $\hat{s}_k$ is the corresponding received symbol at Eve. EVM is particularly relevant to DM because DM intentionally distorts the received constellation outside the intended direction \cite{Daly2009DM, Hong2011DM, Ding2013DM}. It can be computed directly from received IQ samples and does not require hard symbol decisions. However, EVM measures geometric distortion rather than information leakage or privacy; similar EVM values can correspond to different decision statistics at Eve.

\subsection{Physical Layer Randomness}

PLR evaluates the statistical randomness of the bit stream recovered by Eve, providing a cryptographic perspective beyond communication error rates \cite{Ansari2019PLR}. In this approach, Eve's recovered sequence is evaluated using the 15 tests of the NIST Statistical Test Suite \cite{NISTSTS}: Frequency (Monobit), Frequency Within a Block, Runs, Longest Run of Ones in a Block, Binary Matrix Rank, Discrete Fourier Transform (Spectral), Non-overlapping Template Matching, Overlapping Template Matching, Maurer's Universal Statistical, Linear Complexity, Serial, Approximate Entropy, Cumulative Sums, Random Excursions, and Random Excursions Variant. Previous work has shown that antenna subset design can significantly affect randomness in the direction of Eve even when conventional communication metrics appear favorable \cite{Ansari2020HD, Ansari2025SLLHD}.

PLR therefore captures information not available from BER alone, but it requires long bit sequences and multiple statistical tests. It also does not provide a single parameter directly expressing symbol distinguishability. In this work, PLR is instead used to identify a BER region associated with strong statistical randomness and to map that region to a corresponding DP bound.

\subsection{Motivation for a Distinguishability-Based Privacy Metric}

The preceding metrics answer different security questions, as summarized in Table~\ref{tab:metrics_comparison}: BER measures decision errors, secrecy capacity measures confidential rate, mutual information measures average leakage, EVM measures constellation distortion, and PLR measures statistical randomness. None is explicitly defined as a bound on how much Eve's observation distribution can change when the transmitted symbol changes.

Differential privacy provides such a distinguishability bound \cite{Dwork2006DP,Dwork2006Calibrating,Dwork2014DP} and has been widely adopted in privacy-preserving machine learning and local privacy \cite{Abadi2016DP,Duchi2018LDP}. Recent work has also shown that wireless noise, fading, and modulation effects can contribute directly to DP guarantees \cite{Hu2025DPISACFL,Liang2026DPFree,Liang2026DPPerk,Varasteh2026DP}. Motivated by this connection, Section~III treats alternative transmitted symbols as neighboring inputs and Eve's observation as the output of the randomized channel, allowing the DP privacy budget to quantify transmitted symbol distinguishability directly.

%%%%%%%%%%%%%%%%%%%%%%%%%%%%%%%%%%%%%%%%%%%%
\section{Differential Privacy Formulation}
\label{sec:system_model}

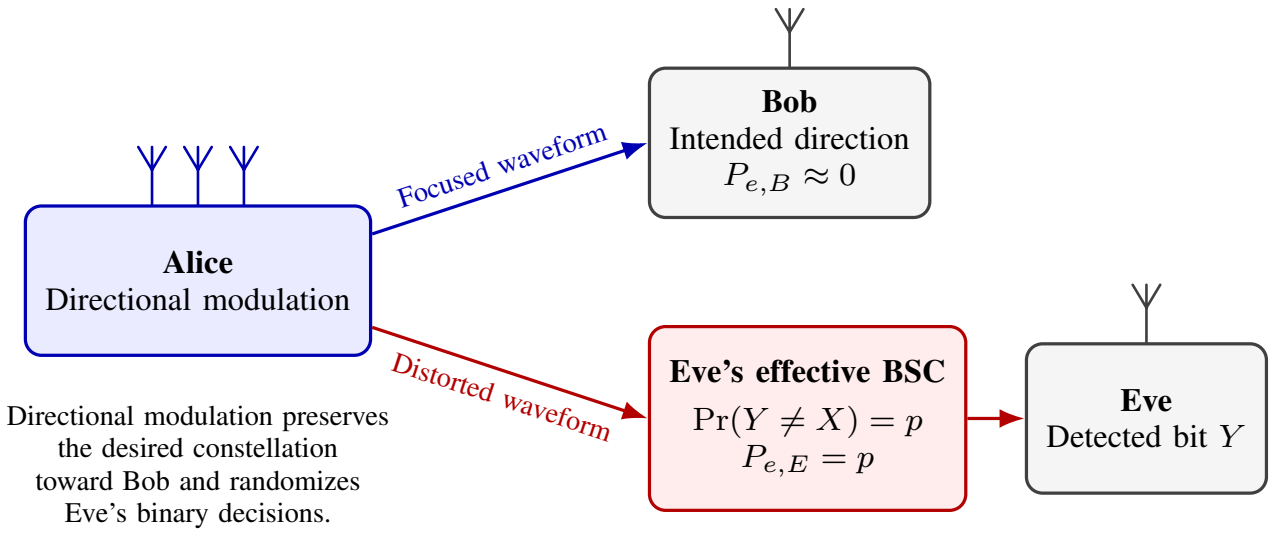
\begin{figure}[t]
\centering
\resizebox{\columnwidth}{!}{%
\begin{tikzpicture}[
    block/.style={
        thick, rounded corners, align=center,
        font=\footnotesize, inner sep=5pt, minimum height=13mm
    },
    txblock/.style={
        block, draw=blue!70!black, fill=blue!8
    },
    receiver/.style={
        block, draw=black!75, fill=gray!8, minimum width=19mm
    },
    channel/.style={
        block, draw=red!70!black, fill=red!7, minimum height=16mm
    },
    signal/.style={
        -{Latex[length=2.2mm]}, thick
    },
    antenna/.pic={
        \draw[line width=0.65pt, line cap=round, line join=round]
            (0,0) -- (0,5mm)
            (-1.2mm,5mm) -- (0,3mm) -- (1.2mm,5mm);
    }
]

\node[txblock] (alice) {
    \textbf{Alice}\\
    Directional modulation
};

\node[receiver, right=24mm of alice, yshift=12mm] (bob) {
    \textbf{Bob}\\
    Intended direction\\
    $P_{e,B}\approx 0$
};

\node[channel, right=24mm of alice, yshift=-12mm] (bsc) {
    \textbf{Eve's effective BSC}\\[1mm]
    $\Pr(Y\neq X)=p$\\
    $P_{e,E}=p$
};

\node[receiver, right=5mm of bsc] (eve) {
    \textbf{Eve}\\
    Detected bit $Y$
};

% Antennas mounted on the top edges.
\foreach \offset in {-4mm,0mm,4mm} {
    \pic[blue!70!black] at ([xshift=\offset]alice.north) {antenna};
}
\pic[black!75] at (bob.north) {antenna};
\pic[black!75] at (eve.north) {antenna};

% Signal paths.
\draw[signal, blue!70!black]
    (alice.15) -- node[above, sloped, font=\scriptsize]
    {Focused waveform} (bob.west);

\draw[signal, red!70!black]
    (alice.345) -- node[below, sloped, font=\scriptsize]
    {Distorted waveform} (bsc.west);

\draw[signal, red!70!black] (bsc.east) -- (eve.west);

\node[
    below=3mm of alice,
    align=center,
    font=\scriptsize,
    text width=37mm
] {
    Directional modulation preserves the desired constellation toward Bob and randomizes Eve's binary decisions.
};

\end{tikzpicture}%
}
\caption{Directional modulation system and the effective Binary Symmetric Channel abstraction. The crossover probability $p$ equals Eve's BER under binary signaling.}
\label{fig:system_bsc}
\end{figure}

Consider a DM transmitter (Alice) equipped with an $N$-element antenna array communicating with a legitimate receiver (Bob) in the desired spatial direction while preventing an unintended receiver (Eve) from reliably recovering the transmitted information, as shown in Fig.~\ref{fig:system_bsc}. Let \(X \in \{0,1\}\) denote the transmitted binary symbol, and let \(Y\) represent Eve's detected symbol. Directional modulation intentionally distorts the received constellation outside the desired spatial direction through beamforming, antenna subset selection, or other spatial signal synthesis techniques. Consequently, the received symbols at Eve experience random decision errors while Bob maintains reliable communication. Throughout this work, the eavesdropper's channel is modeled as a binary symmetric channel, which provides an analytically tractable model for binary modulation schemes. Extension to higher order modulation formats is left for future work.

\subsection{Differential Privacy for Physical Layer Security}

The binary symmetric channel is completely characterized by its crossover probability

\[
p=P_e,
\]
which corresponds to the probability that Eve incorrectly detects the transmitted bit. Therefore, the channel transition probabilities are

\begin{equation}
P(Y|X)=
\begin{bmatrix}
1-p & p\\
p & 1-p
\end{bmatrix},
\label{eq:bsc}
\end{equation}
where

\[
p=\Pr(Y\neq X).
\]
%In DM systems, the crossover probability depends upon the received signal quality at Eve and therefore reflects the effectiveness of the underlying physical layer security mechanism.
%
%When
%
%\[
%p=0,
%\]
%
%Eve perfectly recovers every transmitted bit. Conversely,
%
%\[
%p=0.5
%\]
%
%corresponds to completely random guessing, which has traditionally been regarded as the ideal operating point in directional modulation systems.

%Differential Privacy (DP) provides a worst-case privacy guarantee by limiting an adversary's ability to distinguish between two neighboring observations. Originally developed for privacy-preserving data analysis, DP ensures that the probability of observing a particular output changes only slightly when the underlying input changes.
%
%In the context of directional modulation, neighboring datasets naturally correspond to two neighboring transmitted messages. Since Eve attempts to infer the transmitted symbol from her received observation, differential privacy quantifies the maximum distinguishability between the received distributions corresponding to different transmitted symbols.
%
%Unlike BER, which measures communication reliability, or mutual information, which characterizes average information leakage, differential privacy directly limits the adversary's confidence in distinguishing between neighboring transmitted messages. Consequently, it provides a worst-case privacy guarantee independent of the adversary's computational capability.

\begin{definition}
Consider two neighboring transmitted symbols
$x,x'\in\{0,1\}$. Following the standard definition of differential privacy \cite{Dwork2014DP}, the DM channel satisfies $\epsilon$-Differential Privacy if

\begin{equation}
\Pr(Y=y|X=x)
\le
e^{\epsilon}
\Pr(Y=y|X=x')
\label{eq:dp_definition}
\end{equation}
holds for every possible received observation $y$.
\end{definition}

Equation (\ref{eq:dp_definition}) limits the maximum change in the probability of Eve's observation when the transmitted message changes from one symbol to another. Smaller values of $\epsilon$ therefore imply stronger privacy since the received observations become increasingly indistinguishable from Eve's perspective.

\begin{figure}[t]
\centering
    \includegraphics[width=\linewidth]{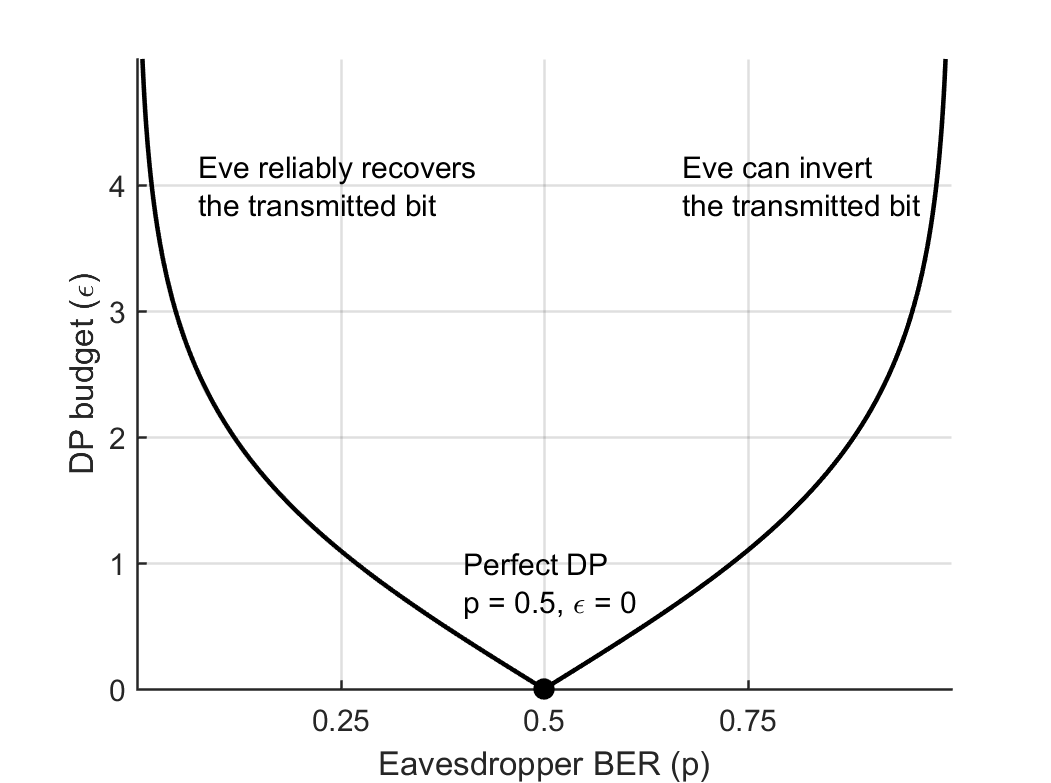}
  \caption{Differential privacy budget as a function of Eve's BER. Perfect privacy occurs only at $p=0.5$. A crossover probability greater than $0.5$ does not provide additional privacy.}
\label{fig:dp_ber}  
\end{figure}

\begin{figure*}[t!]
\centering
    \includegraphics[width=0.8\linewidth]{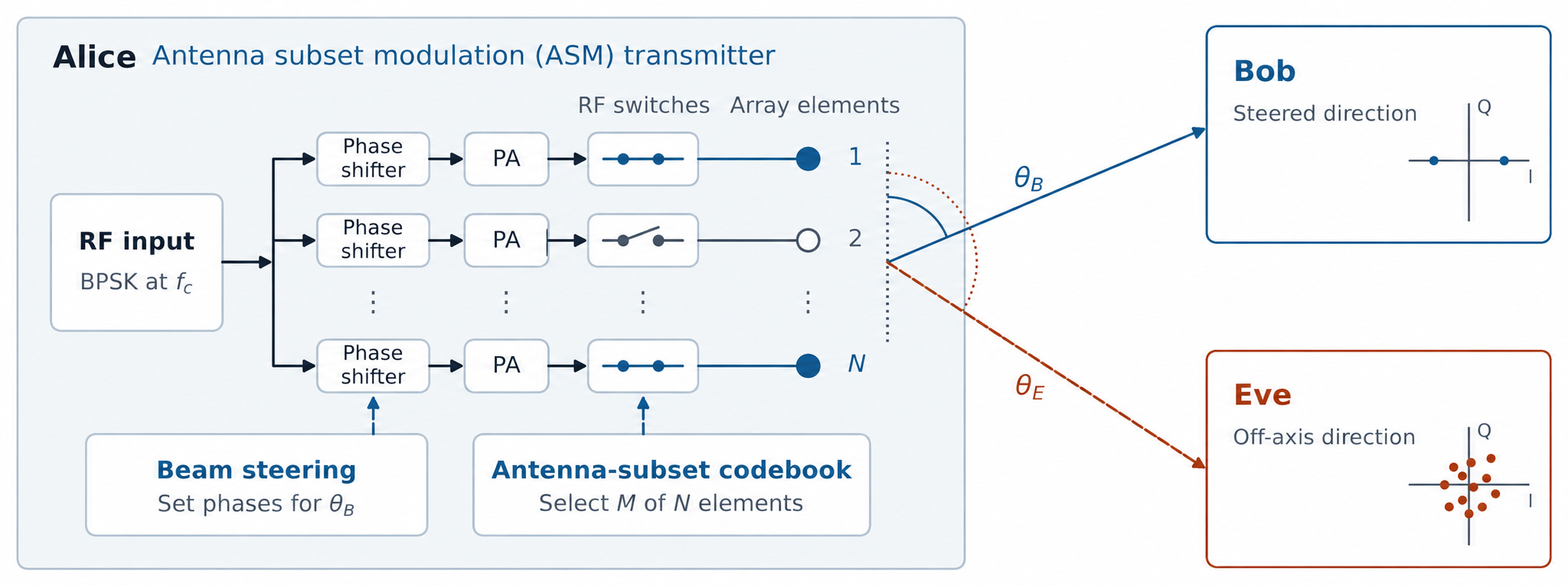}
  \caption{Antenna subset modulation based directional modulation for DP evaluation}
  \label{fig:ASM}    
\end{figure*}

For the BSC in (\ref{eq:bsc}), the differential privacy budget can be obtained directly from the likelihood ratio of Eve's observations. Consider the neighboring transmitted symbols $X=0$ and $X=1$. For the
observation $Y=0$, the corresponding conditional probabilities are

\begin{equation}
\Pr(Y=0|X=0)=1-p
\end{equation}
and

\begin{equation}
\Pr(Y=0|X=1)=p.
\end{equation}
According to the differential privacy condition in Eq.~(\ref{eq:dp_definition}),
\begin{equation}
\frac{\Pr(Y=0|X=0)}
     {\Pr(Y=0|X=1)}
\leq e^{\epsilon}.
\end{equation}
Substituting the BSC transition probabilities gives
\begin{equation}
\frac{1-p}{p}
\leq e^{\epsilon}.
\end{equation}
Similarly, reversing the two neighboring inputs yields the likelihood ratio $p/(1-p)$. Therefore, the smallest privacy budget satisfying the DP condition for all transmitted symbols and observations is

\begin{equation}
\epsilon
=
\ln
\left[
\max
\left\{
\frac{1-p}{p},
\frac{p}{1-p}
\right\}
\right].
\label{eq:epsilon_general}
\end{equation}

The two likelihood ratios in \eqref{eq:epsilon_general} are reciprocals. Let
$a=(1-p)/p$. Since
\[
\ln\left(\max\{a,1/a\}\right)=|\ln a|,
\qquad a>0,
\]
the privacy budget can be written equivalently as

\begin{equation}
\boxed{
\epsilon
=
\left|
\ln
\left(
\frac{1-p}{p}
\right)
\right|.
}
\label{eq:epsilon}
\end{equation}

The absolute value accounts for both $p<0.5$ and $p>0.5$. Fig.~\ref{fig:dp_ber} illustrates the resulting relationship between Eve's BER and the DP budget. The curve is symmetric about $p=0.5$ and attains its unique minimum at this point. For $p<0.5$, increasing BER makes Eve's decisions progressively less reliable and reduces $\epsilon$. For $p>0.5$, Eve can invert her detected bits, resulting in an equivalent BER of $1-p<0.5$. Hence, the BER values $p$ and $1-p$ yield the same privacy budget. For the conventional effective BSC range $0<p\leq0.5$, Eq.~\eqref{eq:epsilon} reduces to

\begin{equation}
\epsilon
= \ln \left(\frac{1-p}{p}\right).
\label{eq:epsilon_effective}
\end{equation}
Thus, the relevant quantity for privacy is not whether the measured BER is numerically large, but how close the effective BER is to the random guessing point of $0.5$. Further analytical properties and supporting derivations of the proposed metric are provided in Appendix~\ref{sec:dp_properties}.

\begin{corollary}
Under the considered BSC model, perfect differential privacy is achieved if and only if Eve's effective BER is $0.5$:
\begin{equation}
\boxed{
\epsilon=0
\iff
\mathrm{BER}=0.5.
}
\label{eq:perfect_dp_ber}
\end{equation}
\end{corollary}

\begin{proof}
Setting $p=0.5$ in Eq.~\eqref{eq:epsilon} gives
\begin{equation}
\epsilon
=
\left|
\ln\left(\frac{1-0.5}{0.5}\right)
\right|
=
0.
\end{equation}
Conversely, $\epsilon=0$ requires
\begin{equation}
\left|
\ln\left(\frac{1-p}{p}\right)
\right|=0,
\end{equation}
which implies
\begin{equation}
\frac{1-p}{p}=1,
\end{equation}
and therefore $p=0.5$.
\end{proof}

This result gives a formal privacy interpretation to the conventional BER$=0.5$ benchmark used in PLS. At $p=0.5$, Eve's conditional observation distributions are identical for the two transmitted binary symbols; hence, her observation provides no basis for distinguishing which symbol was transmitted. Equivalently, Eve can do no better than random guessing. Any departure from $p=0.5$ makes the two symbols increasingly distinguishable and results in $\epsilon>0$.

Fig.~\ref{fig:dp_ber} also highlights an important distinction between communication degradation and privacy. A BER that appears ``high'' from a communication perspective does not necessarily imply strong privacy. For example, $p=0.4$ and $p=0.6$ correspond to exactly the same privacy budget, while only $p=0.5$ achieves $\epsilon=0$. The DP formulation therefore provides a quantitative measure of how far Eve's observation is from the ideal random guessing condition.

%%%%%%%%%%%%%%%%%%%%%%%%%%%%%%%%%%%%%%%
\section{System Model}
\label{sec:system_model}

To evaluate the proposed DP metric, we consider Antenna Subset Modulation (ASM), a DM technique in which only a subset of the available antenna elements is activated during each symbol interval. By changing the active subset over time, ASM preserves coherent reception toward the intended receiver while introducing direction-dependent amplitude and phase variations elsewhere. The considered ASM architecture is illustrated in Fig.~\ref{fig:ASM}. Alice employs an $N$-element antenna array with phase control and RF switching of every element. The phase shifters steer the active elements toward Bob, while the antenna subset codebook determines which $M$ out of the $N$ elements are enabled for a given symbol. The selected elements therefore combine coherently in Bob's direction $\theta_T$, whereas an off-axis receiver at $\theta_E$ observes a subset dependent distorted constellation.

To model this operation, let Bob be located at the known direction $\theta_T$ and Eve at an arbitrary direction $\theta_E\neq\theta_T$. During symbol interval $i$, the active antenna subset is represented by the binary vector
\begin{equation}
\mathbf{b}_i =
[b_{i,0},b_{i,1},\ldots,b_{i,N-1}]^{T},
\qquad
b_{i,n}\in\{0,1\},
\end{equation}
subject to
\begin{equation}
\sum_{n=0}^{N-1} b_{i,n}=M.
\end{equation}
Hence, the complete ASM codebook contains
\begin{equation}
|\mathcal{B}|={N\choose M}
\end{equation}
possible antenna subsets. For an inter-element spacing $d$ and wavelength $\lambda$, we can define the steering vector as
\begin{equation}
\mathbf{a}(\theta)
=
\left[
e^{-j\frac{N-1}{2}\psi(\theta)},
\ldots,
e^{j\frac{N-1}{2}\psi(\theta)}
\right]^T,
\end{equation}
where
\begin{equation}
\psi(\theta)=\frac{2\pi d}{\lambda}\cos\theta.
\end{equation}

Let the $i^{th}$ phase shift keying (PSK) symbol be $s_i=e^{j\phi_i}$ with symbol energy $E_s$. After beam steering compensation toward Bob and antenna subset selection, the transmitted array vector is
\begin{equation}
\mathbf{x}_i
=
\frac{\sqrt{E_s}}{M}
\left[
\mathbf{b}_i\odot\mathbf{a}(\theta_T)
\right]s_i,
\label{eq:asm_tx}
\end{equation}
where $\odot$ denotes the Hadamard product. Assuming a dominant line-of-sight channel, the signal observed at direction $\theta$ is modeled as
\begin{equation}
y_i(\theta)
=
\mathbf{a}^{H}(\theta)\mathbf{x}_i+z_i,
\end{equation}
where $z_i$ denotes complex additive white Gaussian noise (AWGN). Substituting Eq.~(\ref{eq:asm_tx}) gives
\begin{equation}
y_i(\theta)
=
\frac{\sqrt{E_s}}{M}
s_i
\mathbf{a}^{H}(\theta)
\left[
\mathbf{b}_i\odot\mathbf{a}(\theta_T)
\right]
+z_i.
\label{eq:asm_general}
\end{equation}
Defining the subset dependent directional coefficient as
\begin{equation}
g_i(\theta)
=
\frac{1}{M}
\mathbf{a}^{H}(\theta)
\left[
\mathbf{b}_i\odot\mathbf{a}(\theta_T)
\right],
\label{eq:asm_gain}
\end{equation}
the received signal can be written compactly as
\begin{equation}
\boxed{
y_i(\theta)
=
\sqrt{E_s}\,g_i(\theta)s_i+z_i
}.
\label{eq:asm_compact}
\end{equation}
This representation separates the information symbol $s_i$ from the direction- and subset-dependent transformation $g_i(\theta)$.

\subsection{Reception at Bob and Eve}

At Bob's intended direction, $\theta=\theta_T$. Since each active antenna is phase-aligned toward Bob,
\begin{equation}
g_i(\theta_T)
=
\frac{1}{M}
\sum_{n=0}^{N-1} b_{i,n}
=
1.
\end{equation}
Therefore,
\begin{equation}
\boxed{
y_{B,i}
=
\sqrt{E_s}s_i+z_{B,i}
}.
\label{eq:bob_signal}
\end{equation}
The antenna subset variation therefore does not distort the desired constellation at Bob.

For Eve, located at $\theta_E\neq\theta_T$,
\begin{equation}
\boxed{
y_{E,i}
=
\sqrt{E_s}\,g_i(\theta_E)s_i+z_{E,i}
}.
\label{eq:eve_signal}
\end{equation}
Unlike Bob, the coefficient $g_i(\theta_E)$ depends on both Eve's angular position and the antenna subset selected during symbol interval $i$. Because $\mathbf{b}_i$ varies with time, the received symbols at Eve experience subset-dependent amplitude and phase distortions. Consequently, the conditional distributions observed by Eve become less distinguishable as the distortion increases.

This direction-dependent symbol distinguishability forms the basis of the differential privacy analysis developed in the following section. Specifically, the wireless channel is interpreted as a randomized mechanism whose input is the transmitted symbol and whose output is Eve's received observation.

\begin{algorithm}[t]
\caption{SLL Reduction Using Simulated Annealing}
\label{alg:sll_reduction}
\begin{algorithmic}[1]

\Require Number of antennas $N$, number of active antennas $M$,
initial configuration $\mathbf{b}_0$, initial temperature $T_0$,
cooling factor $\beta$, iteration count $I_{\max}$

\Ensure Optimized antenna configuration $\mathbf{b}_{\mathrm{opt}}$

\State $\mathbf{b} \gets \mathbf{b}_0$
\State $T \gets T_0$

\For{$i=1$ to $I_{\max}$}

    \State $T \gets \beta T$

    \State Generate candidate configuration
    \[
    \mathbf{b}^{*} \gets \Call{bitswap}{\mathbf{b}}
    \]

    \State Compute change in SLL cost
    \[
    \Delta E \gets E(\mathbf{b}^{*}) - E(\mathbf{b})
    \]

    \If{$\Delta E < 0$}
        \State $\mathbf{b} \gets \mathbf{b}^{*}$
    \EndIf

\EndFor

\State $\mathbf{b}_{\mathrm{opt}} \gets \mathbf{b}$
\State \Return $\mathbf{b}_{\mathrm{opt}}$

\end{algorithmic}
\end{algorithm}

\begin{algorithm}[t]
\caption{SLL-HD Codebook Optimization}
\label{alg:sll_hd}
\begin{algorithmic}[1]

\Require SLL-optimized codebook $\mathcal{B}_{\mathrm{SLL}}$,
minimum normalized Hamming distance $d_{\min}$

\Ensure SLL-HD optimized codebook $\mathcal{B}_{\mathrm{SLL-HD}}$

\State Initialize
$\mathcal{B}_{\mathrm{SLL-HD}} \gets \emptyset$
\State Select an initial subset
$\mathbf{b}_i \in \mathcal{B}_{\mathrm{SLL}}$
\State Add $\mathbf{b}_i$ to
$\mathcal{B}_{\mathrm{SLL-HD}}$

\ForAll{$\mathbf{b}_j \in \mathcal{B}_{\mathrm{SLL}}$}

    \State Compute normalized Hamming distance
    \[
    d_{ij}
    =
    \frac{1}{N}
    \sum_{n=0}^{N-1}
    |b_{i,n}-b_{j,n}|
    \]
    \If{$d_{ij} \geq d_{\min}$}
        \State Add $\mathbf{b}_j$ to
        $\mathcal{B}_{\mathrm{SLL-HD}}$
        \State $\mathbf{b}_i \gets \mathbf{b}_j$
     \Else
        \State Discard $\mathbf{b}_j$
    \EndIf

\EndFor

\State \Return $\mathcal{B}_{\mathrm{SLL-HD}}$

\end{algorithmic}
\end{algorithm}

\subsection{Optimization Algorithms for DP Evaluation}
The security performance of ASM is governed not only by the time variation of the active antenna subsets, but also by the spatial characteristics of the subsets included in the codebook. Subsets with high sidelobe levels can increase signal leakage toward unintended directions, whereas highly similar subsets may produce less variation in the spatial distortion observed by Eve. To mitigate these effects, we consider two codebook optimization strategies.

The first optimization stage targets the sidelobe level (SLL) of the antenna subsets. Starting from an initial configuration containing $M$ active elements out of $N$, simulated annealing is used to explore neighboring antenna configurations while preserving the number of active elements. At each iteration, a new candidate subset is generated by swapping one active and one inactive antenna position. The radiation pattern of the candidate is then evaluated through the SLL cost function. If the candidate produces a lower SLL than the current configuration, it is retained; otherwise, the current configuration is preserved. Repeating this process over the candidate space progressively removes antenna subsets that produce stronger out-of-main-beam radiation and yields an SLL-optimized codebook. The procedure is summarized in Algorithm~\ref{alg:sll_reduction}.

Although SLL optimization reduces unintended spatial radiation, it does not control the similarity between antenna activation patterns. Two low SLL subsets may still differ in only a few antenna positions, leading to similar spatial patterns across transmissions. To address this, the second optimization stage introduces an inter-subset Hamming-distance (HD) constraint \cite{Ansari2025SLLHD}. Starting from the SLL-optimized codebook $\mathcal{B}_{\mathrm{SLL}}$, an initial subset $\mathbf{b}_i$ is selected as the reference. Each remaining candidate $\mathbf{b}_j$ is compared with the reference using the normalized Hamming distance
\[
d_{ij}
=
\frac{1}{N}
\sum_{n=0}^{N-1}
|b_{i,n}-b_{j,n}|.
\]
A candidate is retained only if $d_{ij}\geq d_{\min}$; otherwise, it is discarded. Each retained subset then becomes the reference for the next comparison. This produces a reduced codebook with both low sidelobe levels and greater variation among successive antenna configurations. The SLL criterion therefore limits signal leakage, while the HD constraint increases spatial diversity at Eve. The procedure is summarized in Algorithm~\ref{alg:sll_hd}.

%Our objective is not only to evaluate ASM itself, but also to study how the choice of antenna subset codebook influences the resulting privacy. We consider three subset selection strategies: randomized antenna subset selection (RASS), sidelobe level optimized antenna subset selection (SLL OASS), and joint sidelobe level and Hamming distance optimized antenna subset selection (SLL-HD OASS). RASS uses the complete set of available antenna combinations without any optimization, SLL OASS retains antenna subsets with reduced sidelobes, and SLL-HD OASS further optimizes the codebook by maximizing the Hamming distance between the subsets.

\begin{figure*} [h]
  \centering  
  \begin{tabular}{cc}
    % Requires \usepackage{graphicx}
    \includegraphics[width=0.33\linewidth]{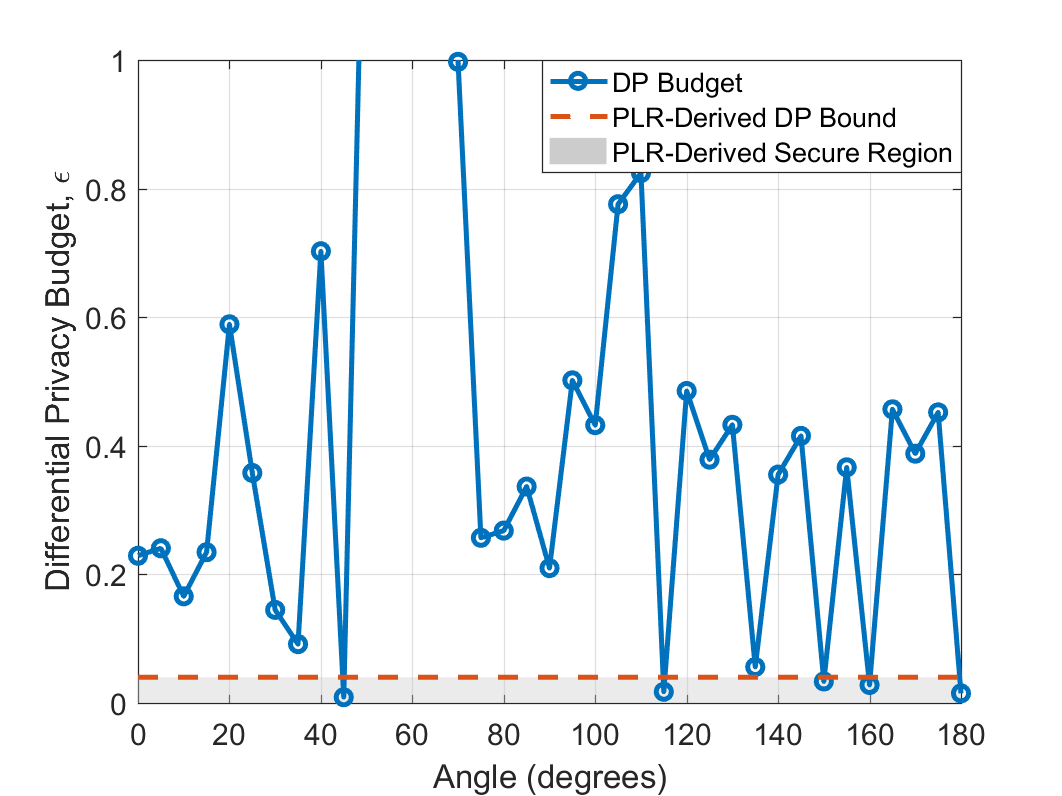}    
    \includegraphics[width=0.33\linewidth]{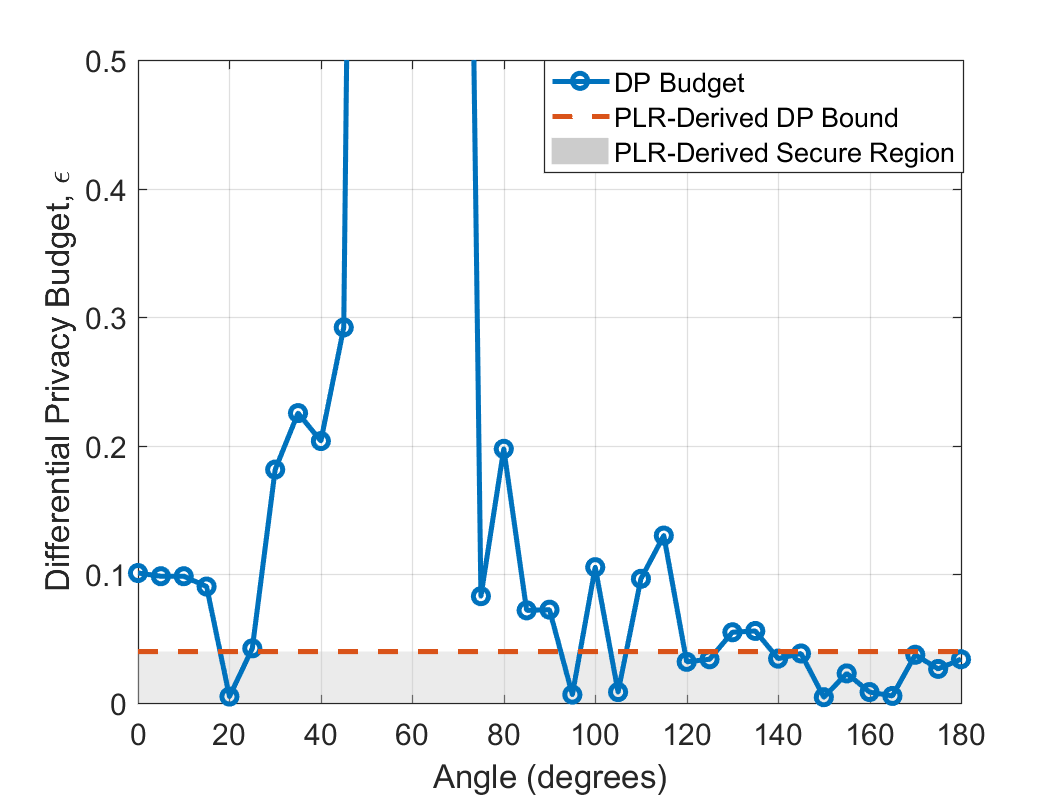}
    \includegraphics[width=0.33\linewidth]{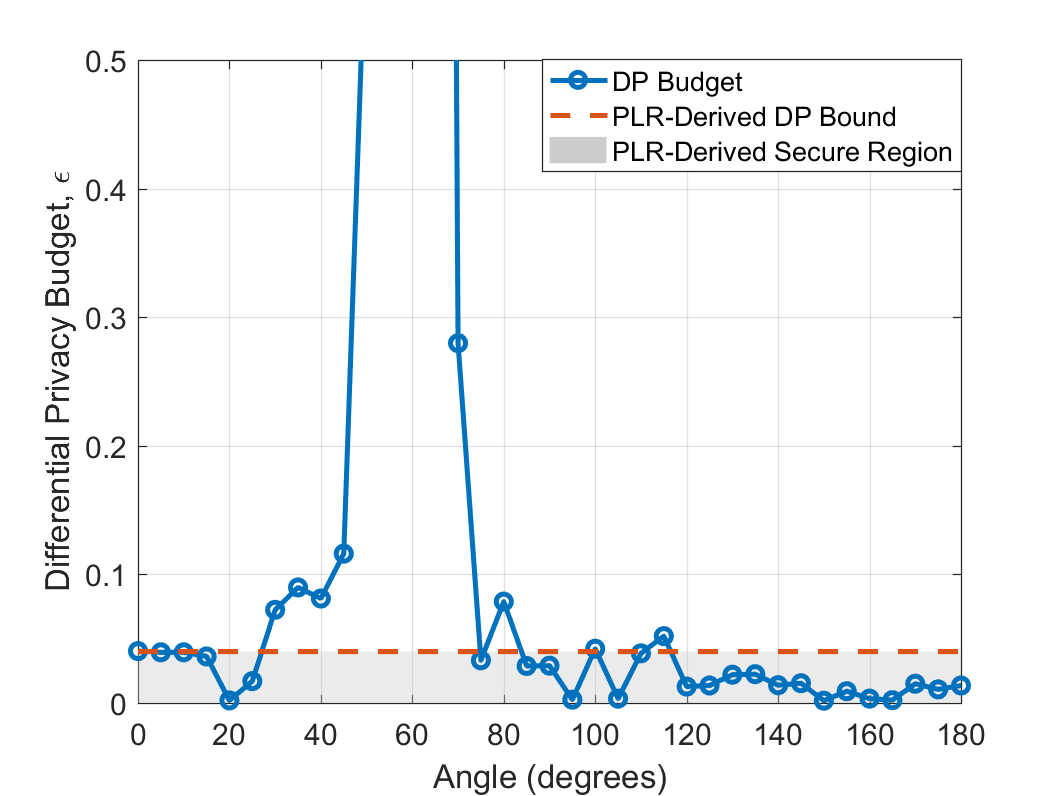}
\\ 
     (a)  \hspace{55mm}   (b) \hspace{55mm}   (c)

  \end{tabular}
\caption{Differential Privacy Budget vs Angle for (a) RASS (b) SLL OASS (c) SLL-HD OASS} 
\label{fig:DPSimulated}
\end{figure*}

%%%%%%%%%%%%%%%%%%%%%%%%%%%%%%%%%%%%%%%
\section{Results}
\subsection{Simulation Setup}

A Multiple-Input Single-Output (MISO) system is considered in which Alice employs an ASM-based ULA with $N=24$ isotropic antenna elements. For each symbol transmission, $M=16$ elements are activated according to the selected antenna subset. The inter-element spacing is fixed at $d=\lambda/2$ to avoid grating lobes. Bob is located at $\theta_T=60^\circ$ with respect to the broadside of the array, while Eve is assumed to be located at an unknown direction outside the main lobe. BPSK modulation is employed, and the phase shifters jointly perform symbol modulation and phase compensation to steer the main beam toward Bob. A dominant line-of-sight link is assumed, and multipath effects are neglected. Accordingly, the received signal is modeled over an AWGN channel with an SNR of $10$ dB. Bob uses a maximum-likelihood (ML) detector for symbol recovery.

To characterize the angular security behavior of ASM, the received signal is evaluated over the complete angular region from $0^\circ$ to $180^\circ$ in increments of $5^\circ$. For each observation angle, $10^8$ QPSK symbols are transmitted and the corresponding BER is measured. The resulting angular BER profile is subsequently used to evaluate the DP metric. For $N=24$ and $M=16$, the total number of possible antenna subsets is
$|\mathcal{B}| = {24\choose16} = 7.35 \times 10^5$. Random antenna subset selection (RASS) uses the complete set of available combinations and therefore provides the largest possible codebook. However, no constraint is imposed on either sidelobe level or similarity between successive antenna subsets.

The first optimized codebook is obtained by applying the SLL reduction procedure described in Algorithm~\ref{alg:sll_reduction}. This stage removes antenna configurations that produce comparatively high sidelobe radiation, thereby reducing signal leakage toward unintended directions. The resulting SLL optimized antenna subset selection (SLL OASS) contains a substantially smaller number of configurations than the original RASS codebook. However, the average SLL of the subsets is lower than RASS. A second optimization stage is then applied to increase the Hamming distance between the antenna subsets. The normalized Hamming distance between two configurations $\mathbf{b}_i$ and $\mathbf{b}_j$ represents the fraction of antenna positions whose activation states differ. In the SLL-HD optimization, a minimum separation threshold of $d_{\min}=0.5$ is imposed, such that retained antenna subsets differ in at least $50\%$ of their antenna positions. The iterative procedure continues until the selected codebook satisfies the required Hamming distance constraint.

The resulting RASS, SLL OASS, and SLL-HD OASS codebooks are then evaluated using the same communication parameters and angular sweep. Their DP budgets are quantified to see how codebook optimization affects the spatial privacy performance of ASM.

\subsection{Simulation Results}
\label{subsec:simulation_results}

In Fig.~\ref{fig:DPSimulated}, the angular differential privacy performance of RASS, SLL OASS, and SLL-HD OASS are plotted. The dashed line represents the PLR-derived privacy bound $\epsilon_{\max}\approx0.04$, the derivation of which can be found in Appendix \ref{sec:nist_dp_bound}. The shaded region identifies angular locations satisfying the proposed DP criterion. Fig.~\ref{fig:DPSimulated}(a) shows the results for RASS, in which no sidelobe or inter-subset optimization is applied. Although RASS produces substantial communication degradation away from Bob, its DP performance varies strongly with angle. The privacy budget remains well above the proposed bound over most directions, with only isolated DP-secure locations, approximately around $45^\circ$, $115^\circ$, $145^\circ$, $155^\circ$, $165^\circ$, and $180^\circ$. The large fluctuations in $\epsilon$ indicates that random subset selection alone does not consistently drive Eve toward the random-guessing condition or DP-secure region.

The effect of SLL optimization is evident in Fig.~\ref{fig:DPSimulated}(b). After applying Algorithm~\ref{alg:sll_reduction}, SLL OASS substantially reduces the privacy budget over a much larger portion of the angular range. DP-secure behavior is observed at several additional directions, including approximately $20^\circ$, $95^\circ$, $105^\circ$, $120^\circ$--$125^\circ$, and much of the region beyond approximately $145^\circ$. This improvement is consistent with the purpose of SLL optimization: reducing radiations outside the main lobe, limiting signal energy available to Eve, and consequently moving the effective BER closer to the random-guessing point. Nevertheless, directions still exceed the DP bound, particularly in the angular regions surrounding the main beam and at a number of other directions. Thus, SLL suppression alone does not guarantee uniform transmitted symbol privacy.

Fig.~\ref{fig:DPSimulated}(c) presents the results after the additional Hamming distance constraint of Algorithm~\ref{alg:sll_hd} is applied. The improvement is considerably more pronounced. Except for the angular region surrounding Bob's intended direction and a small number of isolated off-axis locations, the privacy budget remains close to or below $\epsilon_{\max}$. In particular, most directions beyond approximately $80^\circ$, together with several directions below approximately $25^\circ$, satisfy the proposed DP requirement. This behavior can be understood from the two complementary objectives of the SLL-HD codebook. SLL optimization suppresses unintended spatial radiation, while the Hamming distance constraint forces successive antenna subsets to differ in a larger fraction of their active element positions. Consequently, Eve observes greater variation in the spatial transformation from one transmission to the next, reducing persistent structure in the received symbols. To complement the DP analysis, Appendix~\ref{sec:image_security_metrics} examines the reconstructed images using entropy, NPCR, and UACI. The results show that the angular directions with strong DP performance also tend to produce highly randomized images and strong sensitivity to small changes in the plaintext. This provides further evidence, from the image domain, that the regions identified as DP secure also exhibit strong security against statistical and differential analysis.

%The comparison also illustrates why conventional BER evaluation provides only a partial view of ASM security. RASS, SLL-OASS, and SLL-HD-OASS have all demonstrated strong performance under conventional error-rate based security evaluation in prior ASM studies. However, a BER that is merely described as ``high'' does not indicate how close Eve is to the random-guessing point. The DP representation in Fig.~\ref{fig:DPSimulated} resolves these differences explicitly: angular directions that may appear similarly secure under BER can correspond to substantially different privacy budgets, and some remain outside the PLR-supported DP region. The proposed metric therefore provides a finer-grained view of directional privacy and exposes residual insecure directions that are difficult to identify from BER alone.

%\begin{figure*} [h]
%  \centering  
%  \begin{tabular}{cc}
%    % Requires \usepackage{graphicx}
%    \includegraphics[width=0.35\linewidth]{DPvsAngle_RASS.png}    
%    \includegraphics[width=0.35\linewidth]{DPvsAngle_SLL.png}
%\\ 
%     (a)  \hspace{75mm}   (b)
%
%  \end{tabular}
%\caption{Differential Privacy Budget vs Angle for (a) RASS (b) SLL OASS} 
%\label{HistASM}
%\end{figure*}

%\begin{figure*} [h]
%  \centering  
%  \begin{tabular}{cc}
%    % Requires \usepackage{graphicx}
%    \includegraphics[width=0.45\linewidth]{DPvsAngle_HD.png}    
%    \includegraphics[width=0.45\linewidth]{DPvsAngle_SLLHD.png}
%\\ 
%     (a)  \hspace{75mm}   (b)
%        
%  \end{tabular}
%\caption{Differential Privacy Budget vs Angle for (a) HD OASS (b) SLL-HD OASS} 
%\label{HistPlots}
%\end{figure*}

\begin{figure}[t]
\centering
    \includegraphics[width=\linewidth]{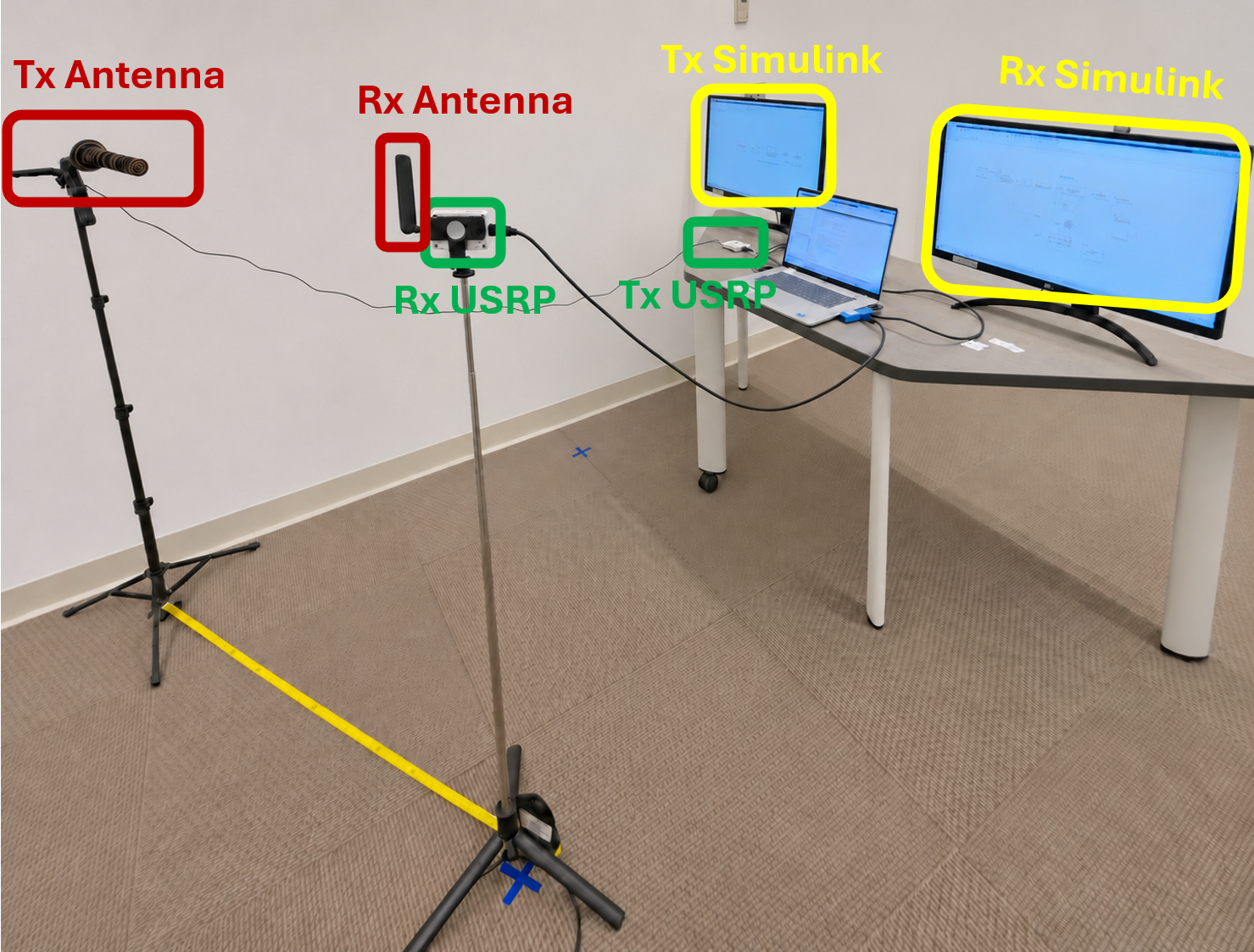}
  \caption{Experimental setup for measurement of DP for different angular directions}
  \label{fig:experimental_setup}   
\end{figure}

\subsection{Experimental Setup}
\label{subsec:experimental_setup}

The proposed DP metric is further evaluated through an experiment. The experimental arrangement is shown in Fig.~\ref{fig:experimental_setup}. Two USRP B205mini-i devices are used as the transmitter and receiver. Both radios operate at a carrier frequency of $2.4$ GHz with a master clock rate of $20$ MHz. The transmit and receive gains are fixed at $60$ dB and $35$ dB, respectively. These gain settings were selected empirically to provide stable line-of-sight reception while retaining sufficient BER variation across the angular measurement range. MATLAB/Simulink is used for baseband signal generation, transmission, reception, and BER estimation. At the transmitter, a sequence of BPSK symbols is generated and pulse-shaped using a raised-cosine filter with a roll-off factor of $0.5$ before transmission through the USRP. At the receiver, the acquired samples are processed using automatic gain control, matched raised-cosine filtering, coarse frequency-offset compensation, symbol synchronization, and carrier synchronization. Frame synchronization is performed using a Barker-13 preamble before the detected bits are compared with the transmitted sequence to obtain the BER.

\begin{figure}[t]
\centering
    \includegraphics[width=0.8\linewidth]{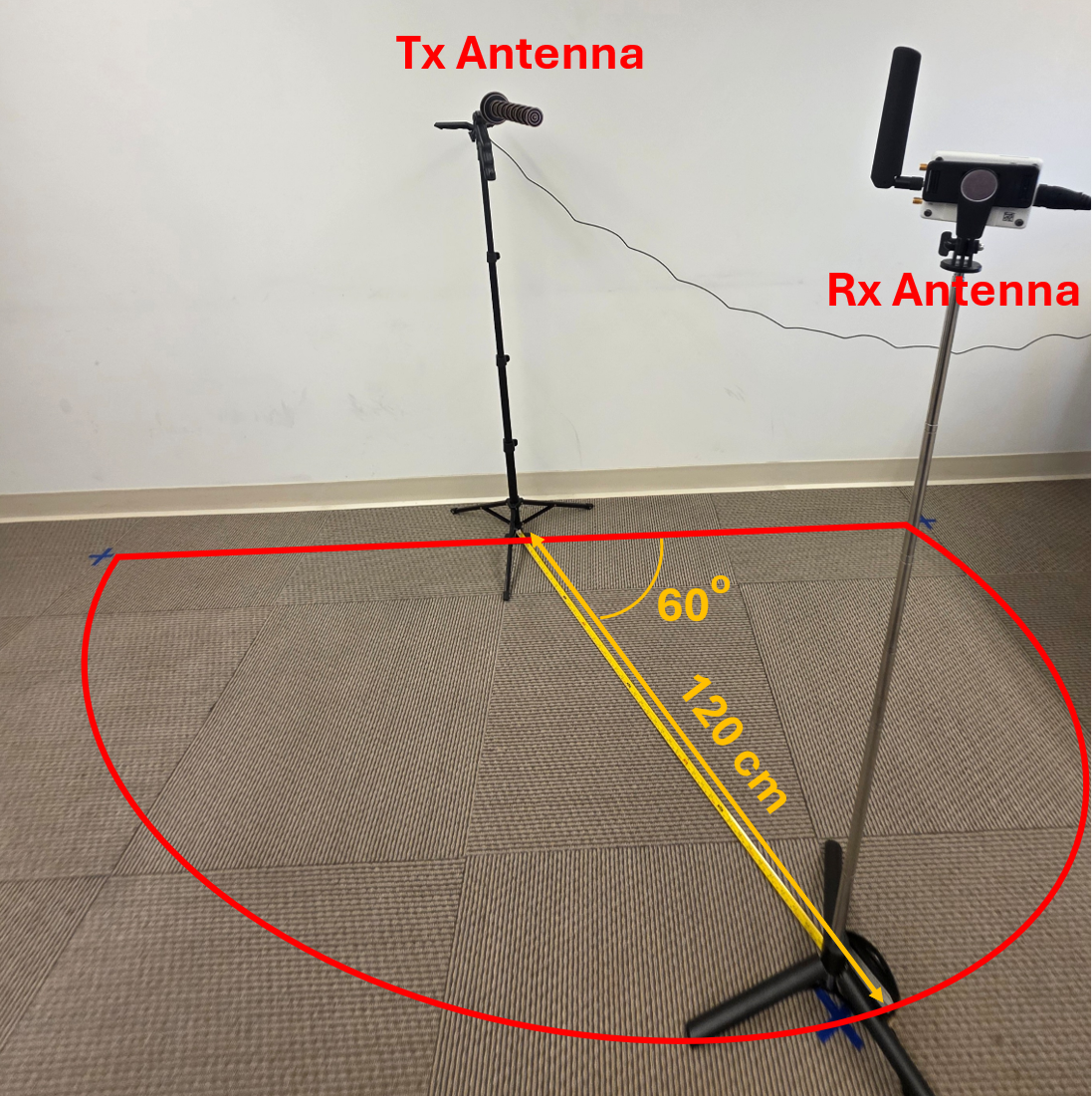}
  \caption{Measurement setup}
  \label{fig:measurement_setup}   
\end{figure}

A highly directional ring-Yagi antenna with a nominal gain of $16$ dBi is used at the transmitter. The maximum antenna dimension is approximately $D=22$ cm. At $2.4$ GHz, the wavelength is $\lambda \approx0.125~\mathrm{m}$. Using the conventional Fraunhofer far-field criterion $R_{\mathrm{FF}} = 2D^2 / \lambda$,
the minimum far-field distance is $ R_{\mathrm{FF}} \approx0.774~\mathrm{m}$. The Tx--Rx separation is therefore fixed at $1.2$ m, which exceeds the calculated far-field distance and ensures that the angular measurements are performed in the far-field region. As illustrated in Fig.~\ref{fig:measurement_setup}, the transmit antenna is oriented toward $\theta_T=60^\circ$, which represents Bob's intended direction. The receiver is then moved along a circular arc of radius $1.2$ m centered at the transmitter. Measurements are collected from $0^\circ$ to $180^\circ$ in increments of $10^\circ$, while the Tx orientation remains fixed. At each angular position, $10^8$ BPSK symbols are transmitted and six independent BER measurements are recorded. The reported BER at each angle is the mean of these six measurements, with the corresponding $95\%$ confidence interval.

\begin{figure}[h]
\centering
    \includegraphics[width=0.9\linewidth]{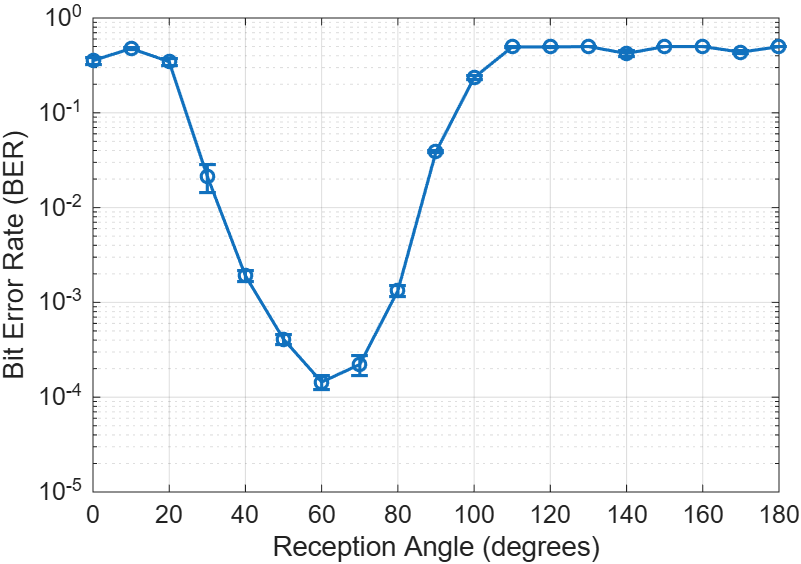}
  \caption{Experimental mean BER with $95\%$ confidence intervals on a logarithmic scale}
  \label{fig:experimental_ber_log}   
\end{figure}

\begin{figure}[h]
\centering
    \includegraphics[width=0.9\linewidth]{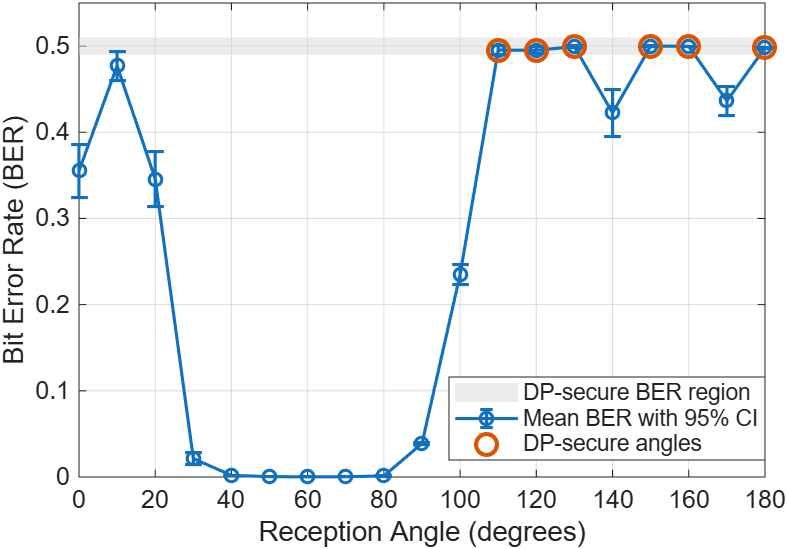}
  \caption{Experimental mean BER with $95\%$ confidence intervals on a linear scale. The shaded region indicates the DP secure BER interval \(0.49\leq p\leq0.51\)}
 \label{fig:experimental_ber_linear}   
\end{figure}

\begin{figure}[t]
\centering
    \includegraphics[width=0.9\linewidth]{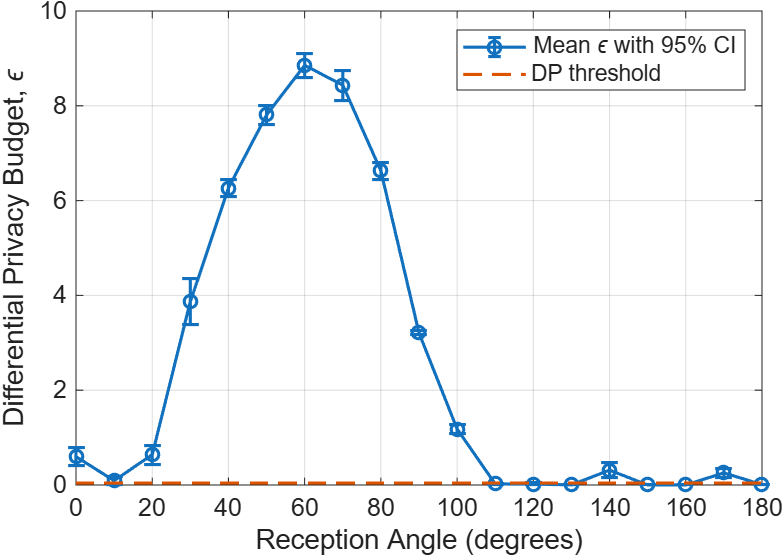}
  \caption{Differential-privacy budget obtained from the experimental BER measurements}
  \label{fig:experimental_dp}   
\end{figure}

\begin{figure}[t]
\centering
    \includegraphics[width=0.9\linewidth]{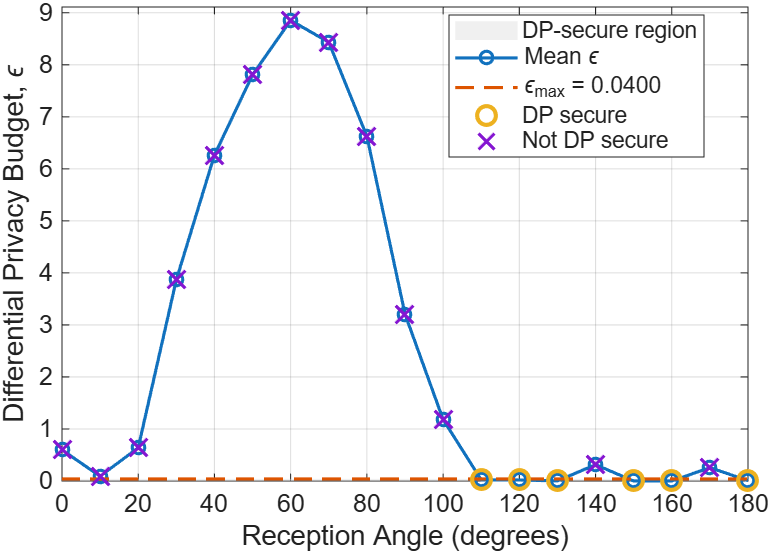}
  \caption{Experimental DP budget relative to the bound \(\epsilon_{\max}\approx0.04\)}
  \label{fig:experimental_dp_classification} 
\end{figure}

\begin{figure}[t]
\centering
    \includegraphics[width=0.9\linewidth]{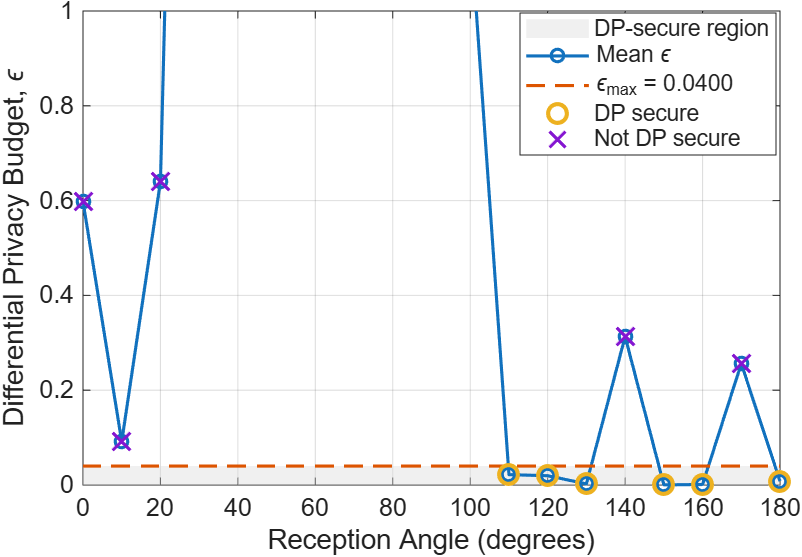}
  \caption{Expanded view of the experimental DP results}
  \label{fig:experimental_dp_zoom}   
\end{figure}

\subsection{Experimental Results}
\label{subsec:experimental_results}

Fig.~\ref{fig:experimental_ber_log} shows the experimentally measured BER as a function of receiver angle using a log scale. Such plots are commonly used in communication system evaluation because they clearly resolve error probabilities spanning several orders of magnitude. From this plot, the expected directional behavior of the antenna is evident. BER is very low around the intended direction of $60^\circ$ and increases substantially as the receiver moves away from the main beam. However, such a representation is not well suited for evaluating privacy. The log scale emphasizes orders-of-magnitude differences at low BER while visually compressing differences close to the random-guessing point. For the privacy problem considered in this work, the relevant question is not merely whether Eve experiences a numerically large BER, but how close that BER is to $0.5$.

The same experimental measurements are plotted on a linear scale in Fig.~\ref{fig:experimental_ber_linear}. Around the intended direction of $60^\circ$, the BER approaches zero, confirming reliable reception within the main beam. As the receiver moves away from this region, the BER increases substantially and approaches $0.5$ over several off-axis directions. The linear representation also reveals appreciable angular variations that are less apparent in the log-scale plot. For example, while several measurements lie very close to $0.5$, the BER decreases to approximately $0.42$ at $140^\circ$ and $0.44$ at $170^\circ$. Thus, off-axis reception that appears broadly similar when viewed as ``high BER'' can still exhibit meaningful differences in its proximity to the random-guessing point.

The proposed DP budget is plotted in Fig.~\ref{fig:experimental_dp} which provides a direct privacy interpretation of the measured BER. Directions with BER close to $0.5$ produce values of $\epsilon$ close to zero, whereas departures from $0.5$ result in progressively larger privacy budgets. The largest values occur around the intended transmit direction, where BER approaches zero and reliable reception is expected. Fig.~\ref{fig:experimental_dp_classification} introduces the PLR-derived privacy requirement satisfying $\epsilon \leq 0.04$ are classified as DP secure, whereas those exceeding this bound are considered outside the proposed privacy region. Based on the measured mean values, the angular locations at approximately $110^\circ$, $120^\circ$, $130^\circ$, $150^\circ$, $160^\circ$, and $180^\circ$ satisfy this criterion. At these locations, the corresponding BER lies within the PLR-supported neighborhood of the random-guessing point.

In contrast, several off-axis directions remain outside the DP-secure region despite exhibiting substantial BER. The measurements at approximately $140^\circ$ and $170^\circ$ provide particularly clear examples: their BER values of roughly $0.42$ and $0.44$, respectively, would ordinarily suggest strong communication degradation, yet the corresponding DP budgets exceed the proposed privacy bound. The experimental results therefore demonstrate that poor communication reliability at Eve does not, by itself, imply that the transmitted symbols satisfy the desired privacy guarantee. Finally, Fig.~\ref{fig:experimental_dp_zoom} provides an expanded view of the low-$\epsilon$ region. This representation makes the separation around $\epsilon_{\max}\approx 0.04$ more visible and shows which angular locations remain inside or outside the proposed privacy region. 

Taken together, Figs.~\ref{fig:experimental_ber_log}--\ref{fig:experimental_dp_zoom} illustrate the central experimental observation of this work. Conventional BER analysis identifies the directions in which Eve experiences degraded communication, while the DP formulation determines whether that degradation is sufficient to place Eve within a quantitatively defined privacy region. The proposed metric therefore provides a finer-grained angular security assessment and distinguishes genuinely DP-secure directions from locations that exhibit high BER but remain outside the desired privacy bound.

%%%%%%%%%%%%%%%%%%%%%%%%%%%%%%%%%%%%%%%
\section{Conclusion}

This paper introduced differential privacy as a metric for transmitted symbol privacy in directional modulation based physical layer security. By modeling Eve's reception as an effective BSC, we derived a direct relationship between BER and the DP privacy budget and showed that perfect privacy occurs only at $\mathrm{BER}=0.5$. The formulation therefore replaces the qualitative notion of a ``high BER'' with a quantitative measure of distance from random guessing. To connect this result with practical statistical security, the NIST Statistical Test Suite was used to identify the BER interval $0.49\leq\mathrm{BER}\leq0.51$, corresponding to approximately $\epsilon\leq0.04$. At this bound, Eve's correct-guessing probability is limited to about $51\%$, corresponding to only a $1\%$ advantage over random guessing and approximately $2\%$ normalized distinguishability of symbols. Simulation results further showed that RASS, SLL OASS, and SLL-HD OASS can exhibit markedly different privacy behavior despite all achieving strong BER based security, with SLL-HD OASS providing the strongest overall DP performance. The SDR experiments confirmed the same distinction in practice. Conventional log scale BER plots can make off-axis reception appear uniformly secure, whereas the DP representation reveals which directions are actually close enough to random guessing to satisfy the proposed privacy bound. Overall, the results show that differential privacy provides a quantitative metric for evaluating physical layer security by explicitly measuring Eve's deviation from random guessing.

%
%%%%%%%%%%%%%%%%%%%%%%%%%%%%%%%%%%%%%%%
%\section*{Acknowledgment}

%\newpage
%\bibliographystyle{IEEEtran}
%\bibliography{IEEE-conference-template-062824}

%%%%%%%%%%%%%%%%%%%%%%%%%%%%%%%%%%%%%%%
\newpage
\bibliographystyle{IEEEtran}

%%%%%%%%%%%%%%%%%%%%%%%%%%%%%%%%%%%%%%%
\appendices

\section{Analytical Properties of Proposed DP Metric}
\label{sec:dp_properties}

This section examines the analytical properties of the proposed differential privacy metric. In particular, we establish its monotonicity, quantify its sensitivity to BER variation, and develop a first-order approximation around the perfectly private operating point. Since a BSC with $p>0.5$ can be converted into an equivalent channel with crossover probability $1-p$ by complementing the detected bits, we define Eve's effective crossover probability as

\begin{equation*}
q
=
\min\{p,1-p\},
\qquad
0<q\leq 0.5.
\label{eq:effective_ber}
\end{equation*}
The proposed privacy budget can then be written without an absolute value as

\begin{equation}
\epsilon(q)
=
\ln\left(\frac{1-q}{q}\right).
\label{eq:epsilon_q}
\end{equation}
This representation accounts for Eve's ability to invert its decisions when $p>0.5$ and expresses privacy in terms of the effective distance from the random guessing point $p=0.5$.

\subsection{Monotonicity}

\begin{theorem}
\label{thm:monotonicity}

The differential privacy budget $\epsilon(q)$ is strictly decreasing over $q\in(0,0.5]$.

\end{theorem}

\begin{proof}

Differentiating (\ref{eq:epsilon_q}) with respect to $q$ gives

\begin{align}
\frac{d\epsilon}{dq}
&= \frac{d}{dq}\left[\ln(1-q)-\ln q\right] \notag\\
&= -\frac{1}{1-q}-\frac{1}{q} \notag\\
&= -\frac{1}{q(1-q)}.
\label{eq:epsilon_derivative}
\end{align}
Since $q(1-q)>0$ for every $q\in(0,0.5]$,

\begin{equation*}
\frac{d\epsilon}{dq}<0.
\end{equation*}
Therefore, $\epsilon(q)$ is strictly decreasing throughout the effective BSC range.
\end{proof}

Theorem~\ref{thm:monotonicity} establishes a one-to-one monotonic relationship between Eve's effective BER $q$ and the proposed privacy budget. Because $q=\min\{p,1-p\}$, the interval $q\in(0,0.5]$ also captures measured BER values above $0.5$ through their equivalent bit-inverted representation. Thus, it is sufficient to characterize the analytical behavior of the metric over the effective BSC range.

\subsection{Privacy Sensitivity}

The magnitude of the derivative in (\ref{eq:epsilon_derivative}) is

\begin{equation}
\mathcal{S}_{\epsilon}(q)
=
\left|
\frac{d\epsilon}{dq}
\right|
=
\frac{1}{q(1-q)}.
\label{eq:privacy_sensitivity}
\end{equation}

The sensitivity indicates how rapidly the privacy budget changes in response to a variation in Eve's effective BER.

\begin{corollary}
\label{cor:min_sensitivity}

The privacy sensitivity is minimized at the perfectly private operating point $q=0.5$, where

\begin{equation}
\mathcal{S}_{\epsilon}(0.5)=4.
\end{equation}

\end{corollary}

\begin{proof}

Differentiating (\ref{eq:privacy_sensitivity}) gives

\begin{equation*}
\frac{d\mathcal{S}_{\epsilon}}{dq}
=
-\frac{1-2q}{q^2(1-q)^2}.
\end{equation*}
For $0<q<0.5$, the numerator $1-2q$ is positive and therefore

\begin{equation*}
\frac{d\mathcal{S}_{\epsilon}}{dq}<0.
\end{equation*}
Thus, the sensitivity decreases as $q$ approaches $0.5$ and achieves its minimum value at the boundary $q=0.5$:

\begin{equation*}
\mathcal{S}_{\epsilon}(0.5)
=
\frac{1}{(0.5)(0.5)}
=
4.
\end{equation*}
\end{proof}

Although $q=0.5$ provides perfect privacy, the nonzero local sensitivity shows that small BER departures from random guessing immediately incur a measurable privacy loss. This observation motivates the derivation of an explicit local approximation.

\subsection{Local Approximation Around Perfect Privacy}

Let the effective crossover probability deviate from $0.5$ by $\delta\geq0$:

\begin{equation}
q=0.5-\delta.
\label{eq:q_delta}
\end{equation}
Substitution into (\ref{eq:epsilon_q}) gives

\begin{equation}
\epsilon(\delta)
=
\ln\left(
\frac{0.5+\delta}{0.5-\delta}
\right)
=
\ln\left(
\frac{1+2\delta}{1-2\delta}
\right).
\label{eq:epsilon_delta_exact}
\end{equation}

\begin{theorem}
\label{thm:local_approximation}

For sufficiently small $\delta$,

\begin{equation}
\epsilon
=
4\delta
+
\frac{16}{3}\delta^3
+
\mathcal{O}(\delta^5).
\label{eq:taylor_epsilon}
\end{equation}
Consequently, the first-order privacy approximation is

\begin{equation}
\boxed{
\epsilon
\approx
4\left|p-0.5\right|
}.
\label{eq:first_order_epsilon}
\end{equation}

\end{theorem}

\begin{proof}
Using the series identity

\begin{equation*}
\ln\left(\frac{1+x}{1-x}\right)
=
2\left(
x+\frac{x^3}{3}+\frac{x^5}{5}+\cdots
\right),
\qquad |x|<1,
\end{equation*}
and setting $x=2\delta$ in (\ref{eq:epsilon_delta_exact}) yields

\begin{align*}
\epsilon(\delta)
&= 2\left[
2\delta + \frac{(2\delta)^3}{3} + \frac{(2\delta)^5}{5}
+ \cdots
\right] \notag\\
&= 4\delta + \frac{16}{3}\delta^3 + \frac{64}{5}\delta^5
+ \cdots.
\label{eq:epsilon_expansion}
\end{align*}
Retaining the first-order term gives

\begin{equation*}
\epsilon\approx4\delta.
\end{equation*}
Since $q=\min\{p,1-p\}$ and $q=0.5-\delta$, it follows that
\[
\delta=0.5-q=|p-0.5|.
\]
Therefore,
\[
\epsilon\approx4|p-0.5|,
\]
which gives the result in Eq.~(\ref{eq:first_order_epsilon}).
\end{proof}

This approximation provides an immediate engineering interpretation of the privacy budget. Near the ideal operating point, every absolute BER deviation of $0.01$ from $0.5$ produces approximately $0.04$ units of privacy loss. 

\begin{figure}[t!]
\centering
    \includegraphics[width=\linewidth]{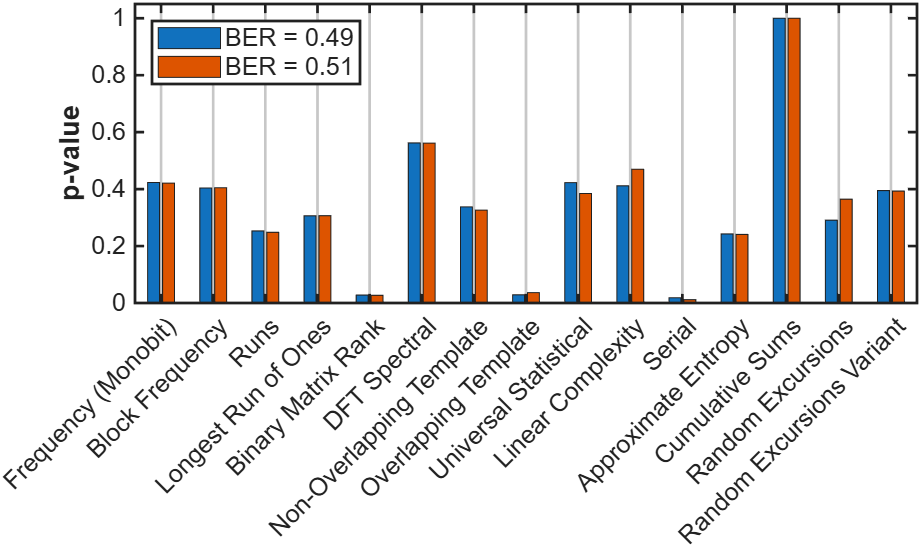}
  \caption{NIST Results}
  \label{fig:NIST}    
\end{figure}

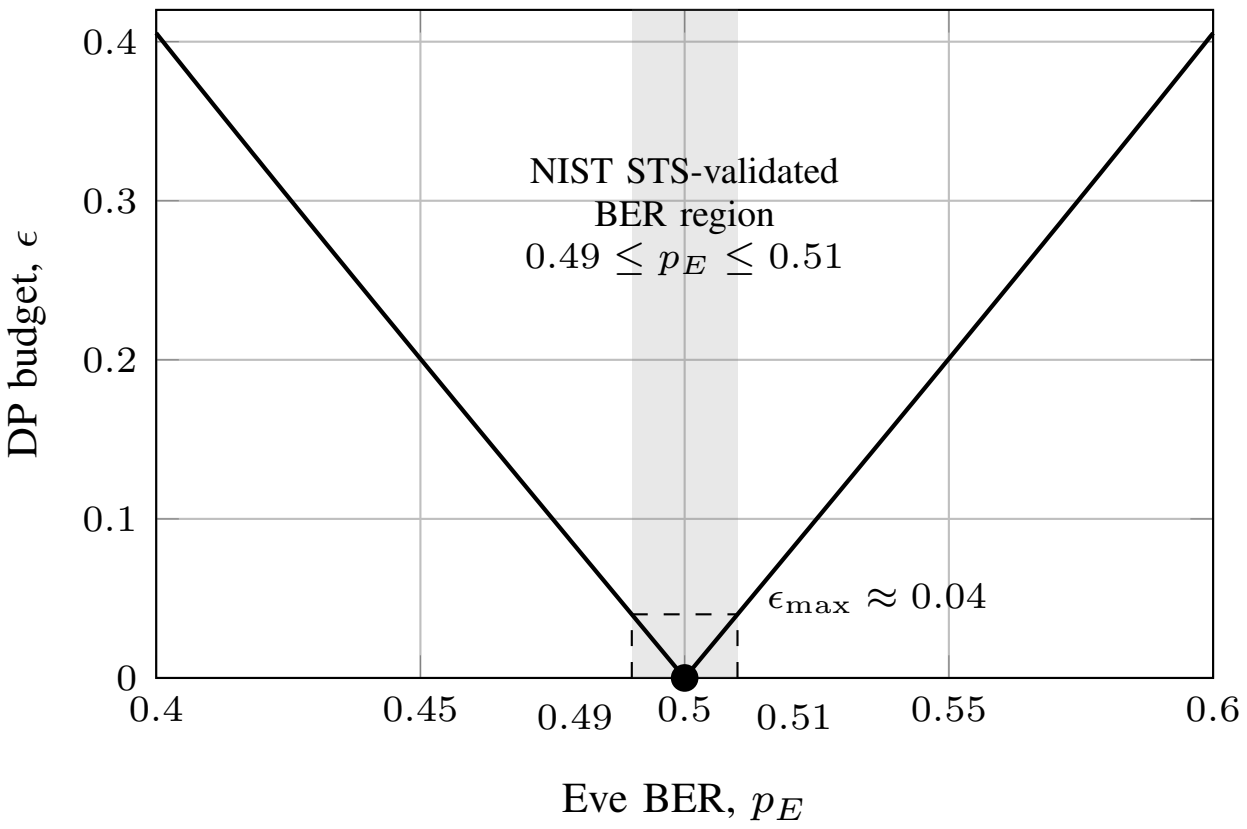
\begin{figure}[t]
\centering

\begin{tikzpicture}

\begin{axis}[
    width=\columnwidth,
    height=0.70\columnwidth,
    xmin=0.40,
    xmax=0.60,
    ymin=0,
    ymax=0.42,
    xlabel={Eve BER, $p_E$},
    ylabel={DP budget, $\epsilon$},
    xlabel style={
        font=\footnotesize,
        yshift=-5pt
    },
    ylabel style={font=\footnotesize},
    xtick={0.40,0.45,0.50,0.55,0.60},
    ytick={0,0.1,0.2,0.3,0.4},
    grid=major,
    tick label style={font=\scriptsize},
    clip=false
]

% Highlight PLR region
\addplot[
    draw=none,
    fill=gray,
    fill opacity=0.18
]
coordinates {
    (0.49,0)
    (0.51,0)
    (0.51,0.42)
    (0.49,0.42)
}
\closedcycle;

% Left side
\addplot[
    thick,
    domain=0.40:0.50,
    samples=150
]
{ln((1-x)/x)};

% Right side
\addplot[
    thick,
    domain=0.50:0.60,
    samples=150
]
{ln(x/(1-x))};

% Perfect privacy point
\addplot[
    only marks,
    mark=*,
    mark size=2.4pt
]
coordinates {(0.50,0)};

% Bound lines
\draw[dashed]
(axis cs:0.49,0)
--
(axis cs:0.49,0.040005);

\draw[dashed]
(axis cs:0.51,0)
--
(axis cs:0.51,0.040005);

\draw[dashed]
(axis cs:0.49,0.040005)
--
(axis cs:0.51,0.040005);

% PLR region label
\node[
    font=\scriptsize,
    align=center
] at (axis cs:0.50,0.29) {
    NIST STS-validated\\
    BER region\\
    $0.49\leq p_E\leq0.51$
};

% epsilon max label
\node[
    anchor=west,
    font=\scriptsize
] at (axis cs:0.512,0.050) {
    $\epsilon_{\max}\approx0.04$
};

% Custom boundary labels
\node[
    anchor=north east,
    font=\scriptsize
] at (axis cs:0.49,-0.005) {
    $0.49$
};

\node[
    anchor=north west,
    font=\scriptsize
] at (axis cs:0.51,-0.005) {
    $0.51$
};

\end{axis}

\end{tikzpicture}

\caption{Mapping of the experimentally observed PLR-valid BER interval
to the proposed differential-privacy budget. The BER range
$0.49\leq p_E\leq0.51$, for which no NIST randomness-test failures
were observed, corresponds to $0\leq\epsilon\lesssim0.04$.}
\label{fig:plr_dp_region}

\end{figure}

\subsection{Probabilistic Interpretation of the Privacy}
\label{subsec:probabilistic_interpretation}

To provide a more intuitive interpretation of the privacy budget, we express $\epsilon$ in terms of Eve's probability of correctly identifying the transmitted binary symbol. For the equivalent BSC,

\begin{equation*}
q(\epsilon)
=
\frac{1}{1+e^\epsilon}.
\end{equation*}
Therefore, Eve's probability of correct inference is

\begin{equation*}
P_{\mathrm{guess}}(\epsilon)
=
1-q(\epsilon)
=
\frac{e^\epsilon}{1+e^\epsilon}.
\label{eq:guess_probability}
\end{equation*}
The corresponding advantage over random guessing is

\begin{equation*}
\mathcal{A}_{\mathrm{guess}}(\epsilon)
=
P_{\mathrm{guess}}(\epsilon)-\frac{1}{2}
=
\frac{1}{2}\tanh\left(\frac{\epsilon}{2}\right).
\label{eq:guess_advantage}
\end{equation*}
Accordingly, a normalized distinguishability measure can be defined as

\begin{equation}
\mathcal{D}(\epsilon)
=
2\mathcal{A}_{\mathrm{guess}}(\epsilon)
=
\tanh\left(\frac{\epsilon}{2}\right).
\label{eq:normalized_distinguishability}
\end{equation}

For the PLR-supported bound $\epsilon_{\max}\approx0.040005$ (derived in Appendix \ref{sec:nist_dp_bound}), the corresponding maximum guessing probability is approximately $0.51$. Eve therefore gains only a $1\%$ advantage over random guessing, while the normalized distinguishability $\mathcal{D}(\epsilon)$ is  $2\%$. This interpretation connects the DP budget to Eve's practical binary inference capability: $\epsilon$ provides the likelihood-ratio privacy bound, while $P_{\mathrm{guess}}$ and $\mathcal{D}$ express the same guarantee in terms of guessing performance.

\begin{figure*} [t!]
  \centering  
  \begin{tabular}{cc}
  \includegraphics[width=42mm]{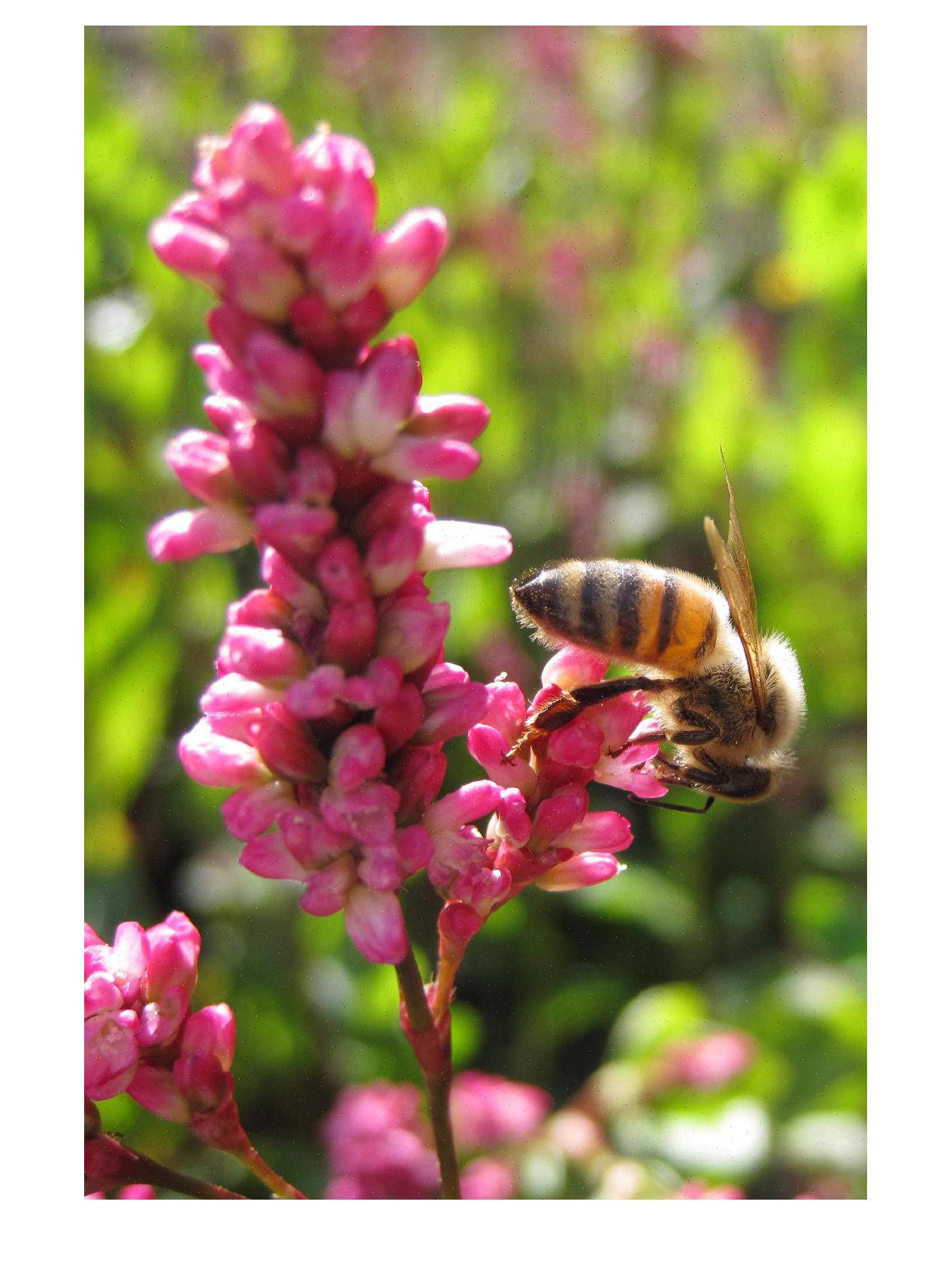}
    \includegraphics[width=42mm]{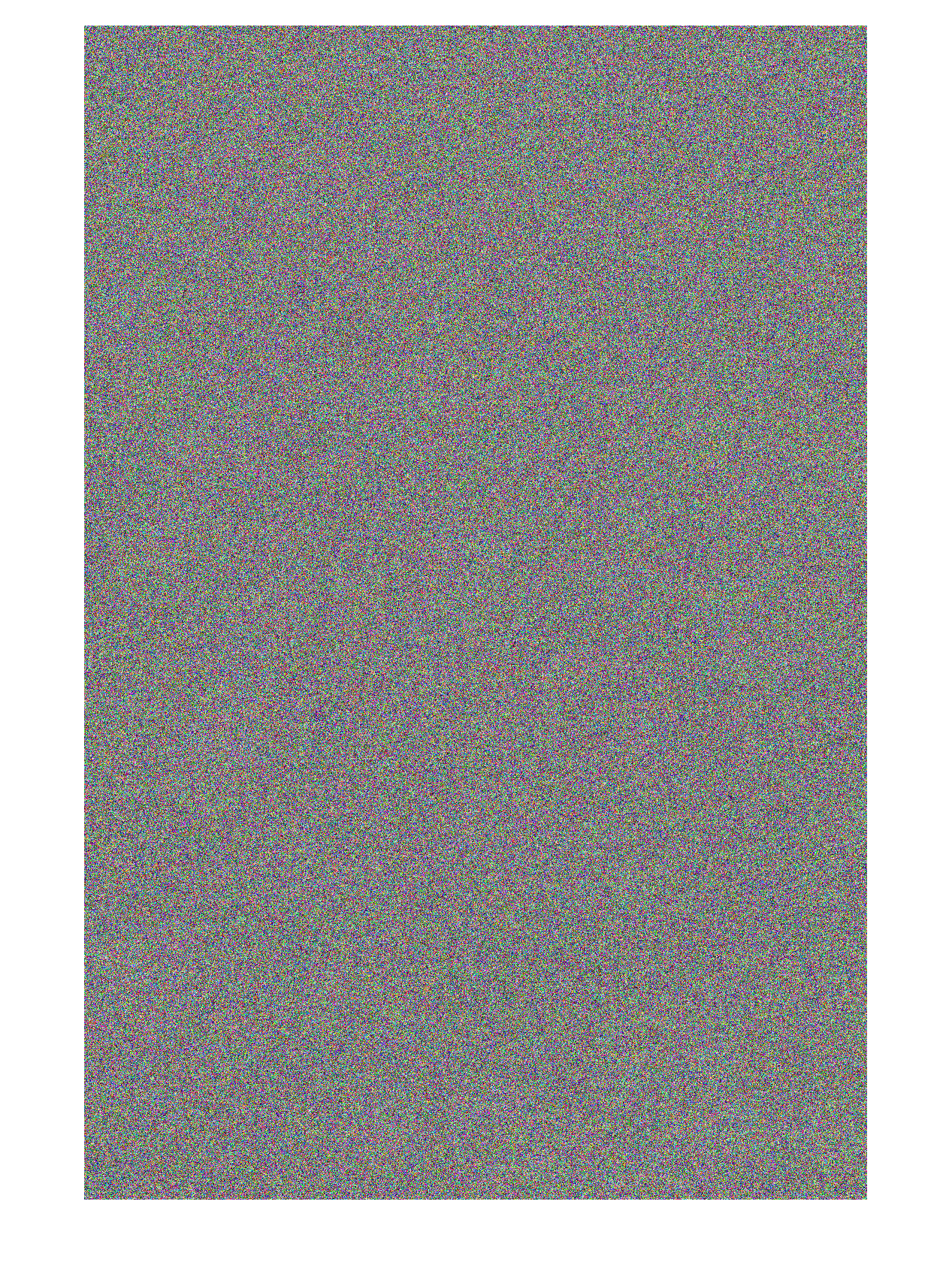}
    \includegraphics[width=42mm]{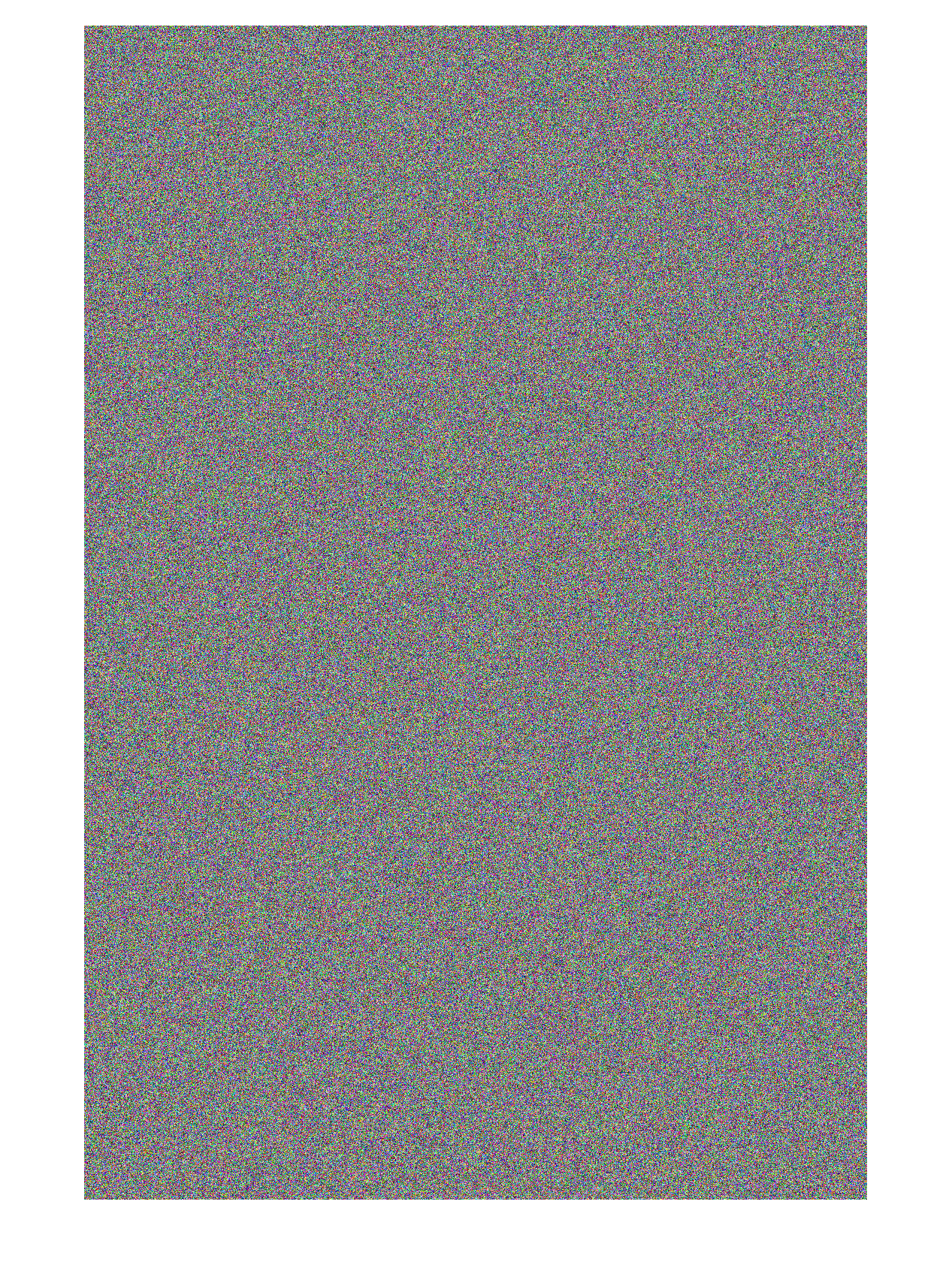}
    \includegraphics[width=42mm]{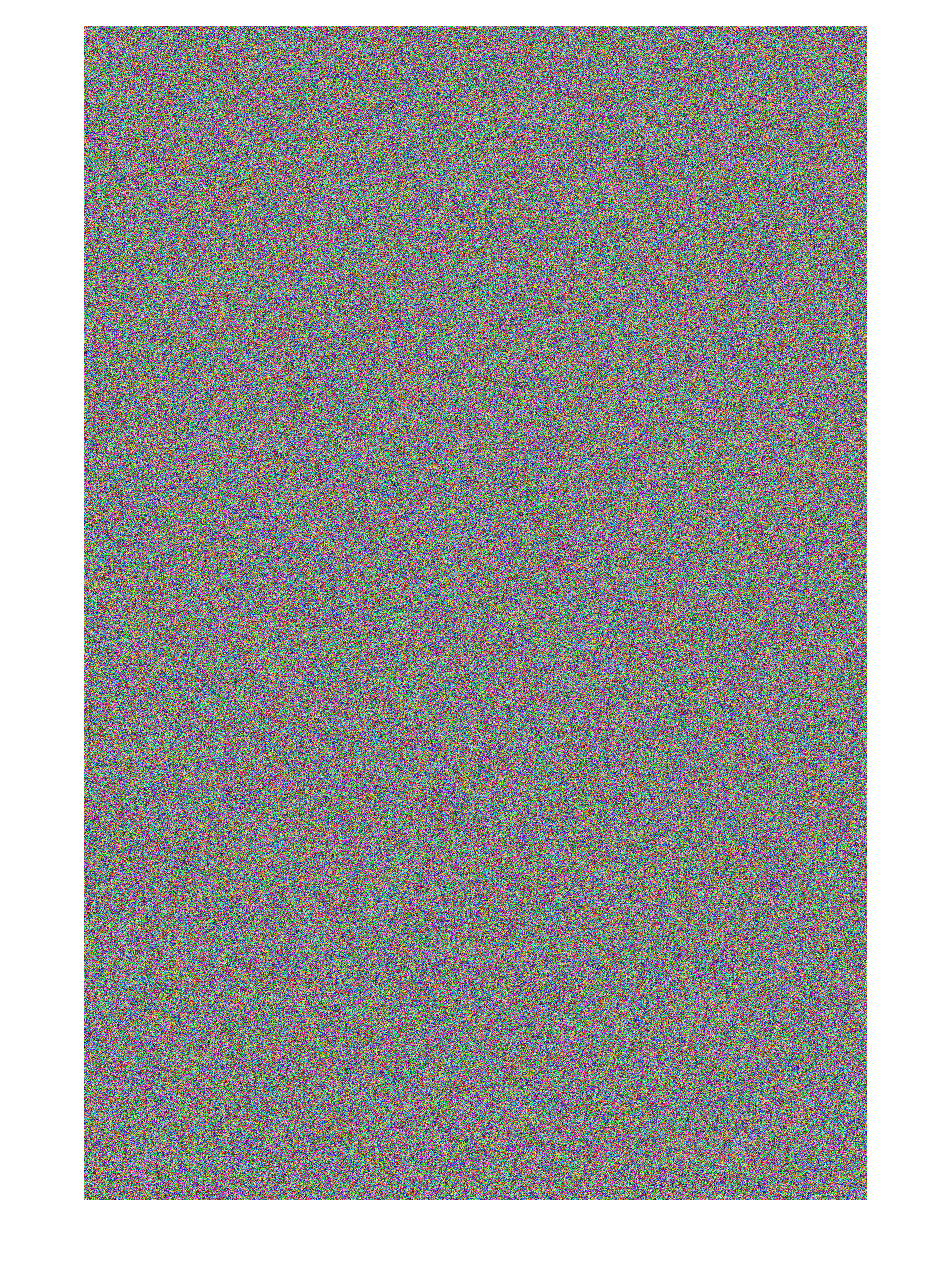}    
\\
     (a)  \hspace{38mm} (b)\hspace{38mm}(c) \hspace{38mm}(d)

  \end{tabular}
  \caption{Images reconstructed (a) in the direction of Bob at $60^\circ$, (b) Eve at $35^\circ$ for RASS, (c) Eve at $95^\circ$ for SLL OASS, and (d) Eve at $95^\circ$ for SLL-HD OASS.} 
\label{fig:Images}
\end{figure*}

\section{PLR-Derived BER/DP Bounds}
\label{sec:nist_dp_bound}

\subsection{NIST-Based Randomness Analysis and DP Bound}
\label{subsec:nist_dp_bound}

The preceding analysis shows that perfect differential privacy is achieved when Eve's BER is $0.5$. In practice, however, the measured BER will generally fluctuate around this value. We therefore seek a practical BER region around $0.5$ for which the binary sequence recovered by Eve remains statistically consistent with randomness. To identify this region, we employ the NIST Statistical Test Suite (STS) \cite{NISTSTS}, following the Physical Layer Randomness (PLR) framework previously used for cryptographic evaluation of directional-modulation systems \cite{Ansari2019PLR, Ansari2025SLLHD}.

The NIST STS comprises 15 statistical tests designed to detect different forms of non-random behavior in binary sequences. These include the Frequency (Monobit), Block Frequency, Runs, Longest Run of Ones, Binary Matrix Rank, Discrete Fourier Transform, Non-overlapping Template Matching, Overlapping Template Matching, Maurer's Universal Statistical, Linear Complexity, Serial, Approximate Entropy, Cumulative Sums, Random Excursions, and Random Excursions Variant tests. Each test evaluates a different statistical property of the recovered bit sequence and produces a corresponding $p$-value.

For each test, the hypotheses are formulated as
\begin{align*}
\mathcal{H}_0 &: \text{the recovered binary sequence is random},\\
\mathcal{H}_1 &: \text{the recovered binary sequence is non-random}.
\end{align*}
Following the NIST criterion, the significance level is selected as
\begin{equation*}
\alpha = 0.01.
\end{equation*}
A test is considered to pass when
\begin{equation*}
p_{\mathrm{NIST}} \geq \alpha,
\end{equation*}
whereas $p_{\mathrm{NIST}} < \alpha$ provides sufficient evidence to reject $\mathcal{H}_0$ for the statistical property examined by that test. Thus, a passing result indicates that the corresponding test does not detect statistically significant non-randomness in the recovered sequence. For tests that produce multiple $p$-values, the minimum value is retained as a conservative representative value, consistent with the PLR methodology in \cite{Ansari2019PLR}. PLR is then calculated as a cumulative sum of all the p-values of 15 randomness tests.

\subsubsection{BER-Conditioned Randomness Evaluation}

The randomness analysis uses the same ASM simulation framework as the BER evaluation. Eve is evaluated from $0^\circ$ to $180^\circ$ in $5^\circ$ increments, and at each angle the recovered binary sequence is used to compute both BER and the 15 NIST STS test results.
Rather than comparing antenna subset selection techniques through aggregate PLR, the objective here is to determine the BER neighborhood around $0.5$ for which no NIST test rejects the randomness hypothesis. The simulations identify the empirical interval

\[
\boxed{0.49 \leq p \leq 0.51.}
\]
Within this region, all 15 NIST tests satisfy the significance criterion of $0.01$. Fig.~\ref{fig:NIST} shows the test results at the two boundary values, $p=0.49$ and $p=0.51$, where every reported $p$-value remains above the threshold. This interval is specific to the considered ASM simulation and should not be interpreted as a universal BER threshold defined by NIST. Rather, it provides an empirically supported region in which Eve's recovered sequence exhibits no detected non-randomness under the complete NIST test suite.

\subsubsection{Mapping the NIST Region to the DP Bound}

The empirically identified BER interval $0.49\leq p\leq0.51$ corresponds to an effective crossover probability $0.49\leq q\leq0.5$, where $q=\min\{p,1-p\}$. Using $ \epsilon(q) = \ln\left(\frac{1-q}{q}\right), $ the maximum privacy budget within this region occurs at $q=0.49$, yielding

\[
\epsilon_{\max}
=
\ln\left(\frac{0.51}{0.49}\right)
\approx 0.040005.
\]
Thus, the NIST-supported BER region corresponds approximately to the DP requirement

\[
\boxed{\epsilon\leq0.04}.
\]
This mapping converts the empirically identified neighborhood around the random-guessing point into a single quantitative privacy bound, as shown in Fig. \ref{fig:plr_dp_region}.

\begin{table*}[t]
\centering
\caption{Image domain security metrics for RASS, SLL OASS, and SLL-HD OASS. The value at $60^\circ$ corresponds to Bob's intended direction, while the minimum and maximum values are evaluated over all off-axis directions.}
\label{tab:image_security_results}
\scalebox{1}{
\begin{tabular}{llccc}
\toprule
\textbf{Metric} & \textbf{Configuration} &
\textbf{At $60^\circ$} &
\textbf{Minimum Off-Axis (Angle)} &
\textbf{Maximum Off-Axis (Angle)} \\
\midrule

Mean RGB entropy (bits)
& RASS        & 7.6049 & 7.9516 ($55^\circ$) & 7.9999 ($35^\circ$) \\
& SLL-OASS    & 7.6049 & 7.9133 ($55^\circ$) & 7.999965 ($95^\circ$) \\
& SLL-HD-OASS & 7.6049 & 7.9254 ($55^\circ$) & 7.999955 ($95^\circ$) \\
\midrule

NPCR (\%)
& RASS        & 0.000 & 90.934 ($55^\circ$) & 99.975 ($35^\circ$) \\
& SLL-OASS    & 0.000 & 82.154 ($55^\circ$) & 99.978 ($95^\circ$) \\
& SLL-HD-OASS & 0.000 & 85.278 ($55^\circ$) & 99.979 ($95^\circ$) \\
\midrule

UACI (\%)
& RASS        & 0.000 & 20.134 ($55^\circ$) & 36.345 ($35^\circ$) \\
& SLL-OASS    & 0.000 & 15.981 ($55^\circ$) & 36.466 ($95^\circ$) \\
& SLL-HD-OASS & 0.000 & 17.178 ($55^\circ$) & 36.580 ($95^\circ$) \\

\bottomrule
\end{tabular}
}
\end{table*}

\section{Image-Domain Security Analysis}
\label{sec:image_security_metrics}

The DP analysis in Section~V identifies angular regions in which Eve's recovered symbols approach the random-guessing condition. To further examine the security behavior of these regions at the application level, we evaluate the reconstructed images using information entropy and differential attack metrics. The purpose of this analysis is to determine whether the angular locations exhibiting strong DP performance also demonstrate desirable image security characteristics.

Information entropy is first used to quantify the randomness of the reconstructed image. For an 8-bit image channel, an entropy approaching $8$ bits indicates a highly unpredictable pixel distribution. At Bob's intended direction of $60^\circ$, all three antenna configurations reproduce the transmitted image correctly, giving a mean RGB entropy of $7.6049$ bits. In contrast, the entropy increases substantially at off-axis directions and approaches the ideal value of $8$ bits. In particular, RASS reaches an entropy of approximately $7.9999$ at $35^\circ$, while SLL OASS and SLL-HD OASS reach approximately $7.99997$ and $7.99996$, respectively, at $95^\circ$. Representative reconstructed images at these locations are shown in Fig.~\ref{fig:Images}, where the transmitted image structure is no longer visually recoverable. Note that these are the same directions which are also DP secure in Fig. \ref{fig:DPSimulated}.

The resistance of the considered schemes to differential attacks is evaluated using the Number of Pixel Change Rate (NPCR) and Unified Average Changing Intensity (UACI). In this analysis, a small perturbation is introduced into the plaintext image and the corresponding output images are compared. NPCR quantifies the percentage of pixel locations affected by the perturbation, whereas UACI measures the average change in pixel intensity. Large NPCR and UACI values indicate strong sensitivity to small changes in the input, making it difficult for an adversary to infer a relationship between changes in the plaintext and the resulting received image. As summarized in Table~\ref{tab:image_security_results}, all three antenna-subset selection schemes exhibit strong off-axis differential sensitivity. The maximum NPCR values reach approximately $99.98\%$, while UACI reaches approximately $36\%$. These results indicate that even a small modification to the transmitted image can produce widespread changes in Eve's recovered image at unintended directions, providing strong resistance to differential analysis.

More importantly, the image domain results are consistent with the angular behavior observed in the proposed DP analysis. Directions associated with small privacy budgets also exhibit near-maximum entropy and strong differential sensitivity, indicating that the symbol level uncertainty captured by $\epsilon$ is accompanied by substantial statistical and image level security. The image results therefore provide complementary evidence that the regions identified as DP secure also exhibit strong resistance to image-based statistical and differential analysis.

\end{document}